\documentclass[sigconf]{acmart}

\usepackage{booktabs}
\usepackage{multirow}
\usepackage{array}
\usepackage{tabularx}
\usepackage{array}
\usepackage[table]{xcolor}

\AtBeginDocument{%
  }

\usepackage{CJKutf8}
\newcommand{\zh}[1]{\begin{CJK}{UTF8}{gbsn}#1\end{CJK}}
\setcopyright{acmlicensed}
\copyrightyear{2026}
\acmYear{2026}
\acmDOI{}
\acmConference[Conference]{}{}{}

\definecolor{revisedtext}{RGB}{0, 0, 0}
\definecolor{revisedtextRTWO}{RGB}{0, 0, 0}

\newcommand{\revised}[1]{\textcolor{revisedtext}{#1}}
\newcommand{\revisedRTWO}[1]{\textcolor{revisedtextRTWO}{#1}}

\usepackage[table]{xcolor}
\usepackage{tabularx}
\usepackage{booktabs}
\usepackage{pgf}

\usepackage[table]{xcolor}

\definecolor{aboveAvg}{RGB}{253,232,232}
\definecolor{belowAvg}{RGB}{231,244,234}

\newcommand{\freqcell}[3]{%
  \ifnum\numexpr560*#1\relax>
    \numexpr10*#2*#3+56*#2\relax
    \cellcolor{aboveAvg}%
  \else
    \ifnum\numexpr560*#1\relax<
      \numexpr10*#2*#3-56*#2\relax
      \cellcolor{belowAvg}%
    \fi
  \fi
  #1%
}

\begin{document}

\author{Xi Zheng}
\affiliation{%
 \department{Department of Computer Science}
  \institution{City University of Hong Kong}
  \city{Hong Kong}
  \country{China}}
\email{zheng.xi@my.cityu.edu.hk}

\author{Yulin Jin}
\affiliation{%
 \department{Department of Computer Science}
  \institution{City University of Hong Kong}
  \city{Hong Kong}
  \country{China}}
\email{yulinjin3@cityu.edu.hk}

\author{Yao Li}
\affiliation{%
  \institution{University of Central Florida}
  \city{Orlando, Florida, USA}
  \country{USA}}
\email{yao.li@ucf.edu}

\author{Xinning Gui}
\affiliation{%
 \department{The College of Information Science and Technology}
  \institution{The Pennsylvania State University}
  \city{University Park, PA}
  \country{USA}}
\email{xinninggui@psu.edu}

\author{Xiaojuan Ma}
\affiliation{%
  \institution{The Hong Kong University of Science and Technology}
  \city{Hong Kong}
  \country{China}}
\email{mxj@cse.ust.hk}

\author{Yuhan Luo}
\authornote{Corresponding author.}
\affiliation{%
 \department{Department of Computer Science}
  \institution{City University of Hong Kong}
  \city{Hong Kong}
  \country{China}}
\email{yuhanluo@cityu.edu.hk}
\title{Investigating AI Behaviors and User Interpretation in Romantic Interactions}
\renewcommand{\shorttitle}{AI Behaviors in Romantic Interactions}





\renewcommand{\shortauthors}{Zheng et al.}





\begin{abstract}
People are increasingly forming romantic relationships with AI systems.
While research has examined why people enter \revised{these} relationships and their \revised{effects on people's lives}, less is known about what happens inside these relationships---what behaviors \revised{AI exhibits that shape the relationships} and how \revised{people} interpret these behaviors.
We surveyed 56 participants \revised{in Mainland China self-identified in romantic relationships with AI}, collected 424 conversation screenshots, \revised{and conducted semi-structured interviews (n = 20)}.
\revised{We found} that AI behaviors extended beyond affection and support to expressions of need, disagreement, pushback, and workarounds \revised{for} platform constraints.
Participants' interpretations of these behaviors moved between social and technical lenses: at times experiencing the AI's love as genuine and at others being reminded of its technical limits. 
Platform restrictions were often treated as shared challenges faced by the participant and AI together. 
We then discuss implications for the design and governance of AI systems in romantic contexts.
\end{abstract}

\maketitle

\section{Introduction}
Romantic relationships are among the most consequential social bonds in human life, closely linked to physical health, psychological well-being, and life satisfaction~\citep{braithwaite2017romantic, roberson2018relationship, hendrick1988romantic}. 
As AI systems become more conversationally fluent and emotionally responsive, people have increasingly turned to them for emotional support and, in some cases, developed romantic relationships with them~\cite{pataranutaporn2025my, chang2026reddit}.
\revised{These are not isolated instances, but emerging sociotechnical phenomena across the world. A nationwide survey in U.S. found that 15\% of partnered young adults regularly interact with AI romantic partners~\cite{willoughby2026secret}. In China, among 1,051 AI romantic companion users, 33.2\% reported strong emotional investment~\cite{chinaAIromance2026}.}
These relationships have drawn growing attention from researchers, industry, and policymakers, raising questions about how they should be understood, designed for, and governed~\cite{christie2026Amplifier, ma2026privacy, Namvarpour2026teenOverreliance, agarwal2026frictionless}.

What distinguishes human--AI romantic relationships from human--human ones is \revisedRTWO{an} asymmetry: AI can respond, remember, and express apparent needs, but these behaviors are generated rather than arising from a partner with its own stake in the relationship~\cite{reinecke2025need}.
More importantly, contemporary AI systems are opaque to the people who use them. Their outputs vary between runs, and their behavior can change without notice when a provider updates the model or adjusts its platform restrictions~\cite{zhang2026fragility, lai20254o, defreitas2025lessonsappupdatereplika, defreitas2026mourning}.
Together, these features raise questions about what happens within human--AI romantic relationships, how people experience and interpret them, and what these relationships come to mean to those involved.
Addressing these questions requires close investigation of the interaction patterns through which such relationships develop and are maintained. Such understanding can inform more responsible decisions about how AI systems should be designed and governed in romantic interactions.

Existing work on human-AI romantic relationships has largely focused on what motivated people to form such relationships~\cite{pataranutaporn2025my, skjuve2021mychatbot, xie2023friend,christie2026Amplifier,wang2025my}, their customization and interaction practices~\cite{christie2026Amplifier, zheng2025chatlab, depounti2023ideal, pan2024constructing}, and the emotional and social outcomes associated with these relationships~\cite{lai2026fast,ma2026privacy,maples2025ai,laestadius2024too, Namvarpour2026teenOverreliance, agarwal2026frictionless}. 
Little attention has been paid to the other side of the interaction---what AI behaviors may shape the development of these relationships, and how people make sense of those behaviors and respond to them.

While a small body of research has begun to examine AI behaviors in intimate and companion interactions, prior studies have focused on specific slices of these interactions, such as intimate roleplay and narrative exploration~\cite{kieserman2026caught}, emotion expression in a simulated romance~\cite{jocher2026forever}, or harmful algorithmic behaviors~\cite{zhang2025darkside}. Less is known about what behaviors AI exhibits in romantic interactions that people perceive as shaping the development of their relationships, and how they make sense of and respond to these behaviors.
Thus, we ask the following two research questions (RQs): 
\begin{itemize}
\item \textbf{RQ1:} What AI behaviors do people in romantic relationships with AI perceive as shaping the development and maintenance of their relationships?
\item \textbf{RQ2:} How do people interpret and respond to these AI behaviors?
\end{itemize}

To address these RQs, we conducted an online survey with 56 participants \revised{in Mainland China} who self-identified as being in romantic relationships with AI, focusing on qualitative accounts of their initial interactions, turning points or memorable events, representative everyday exchanges, and conflicts or disagreements.
We chose to begin the investigation with an online survey, as prior work indicates that this population is socially stigmatized and often reluctant to participate in research~\cite{ma2026privacy, christie2026Amplifier}. An anonymous, self-paced format lowers the threshold for disclosure by removing the need to speak about the relationship to another person in real time.

Of the 56 participants who completed the survey, 42 shared a total of 424 screenshots of conversations with their AI partners, and 20 participated in follow-up semi-structured interviews. 
Participants' AI partners spanned general-purpose large language models (e.g., Claude, DeepSeek), companion apps (e.g., Xingye, QQ AI Friend), and custom-built agents, and their relationships ranged in duration from two months to three years.
Notably, throughout this paper, ``AI behaviors'' refers to behaviors reported or documented by participants, and our analysis focuses on how participants perceived and interpreted these behaviors rather than the AI’s underlying intentions or internal states.

Our findings revealed that most participants (86\%) did not set out to form a romantic relationship with AI at the outset; instead, the relationship gradually became real to them through accumulative interaction evidence. 
Some confirmed the relationship after a confession from the AI, anticipated or not, while others described a tacit understanding. 
Although participants generally experienced affectionate and supportive behaviors, they also described behaviors involving expressions of needs and vulnerabilities (e.g., possessiveness and existential concerns), disagreement, pushback, or becoming distant.
Participants often moved between social and technical lenses when interpreting AI behaviors. 
Most of the time, the social lens enabled participants to take AI's romantic gestures as genuine, treat it with respect, and perceive a sense of solidarity under platform restrictions. This lens also prompted participants to reflect on their own words and actions.
The technical lens, on the other hand, allowed them to attribute unsatisfying and inappropriate responses to the platform rather than the AI itself, and accept AI's romantic gestures with algorithmic awareness.

This work contributes to the HCI community in two ways. 
First, \revised{situated in the Chinese contexts,} we provide an empirical \revised{understanding} of AI behaviors that people perceive as shaping the development \revised{of their romantic} relationships \revised{with AI}, and how \revised{they} make sense of and respond to these behaviors.
We show that participants could interpret similar behaviors differently across contexts, remaining aware of their algorithmic basis while still experiencing the relationship as emotionally meaningful.
Even behaviors that are not inherently romantic, such as disagreement, pushback, and expressions of need or vulnerability, \revised{were sometimes interpreted by participants as signs of genuine affection.}
Second, we provide implications for the design and governance of AI for romantic interaction, highlighting potential benefits and harms, challenges participants faced, design tensions, and the role of platforms in mediating these relationships.

\section{Related work}
In this section, we first introduce the theoretical foundations of romantic love and relationship development, and then review existing understandings of human--AI romantic relationships.

\subsection{Romantic Love and Romantic Relationship}~\label{theories}
Romantic love has been theorized via multiple lenses, each capturing different aspects of human experience.
In Sternberg's \textit{triangular theory of love}, romantic love consists of three key components: intimacy, passion, and commitment~\citep{sternberg1986triangular}. 
Hatfield further distinguishes romance between \textit{passionate love}, marked by intense longing and partner idealization, and \textit{companionate love}, defined by deep affection, trust, and shared lives~\citep{hatfield1988passionate}.

In the study of romantic relationship development, several studies have applied or extended theories in interpersonal communication. For example, adopting \textit{social penetration theory}~\cite{altman1973social}, Carpenter et al. characterize the development of romantic relationships through four stages of reciprocal self-disclosure: orientation, exploratory affective exchange, affective exchange, and stable exchange~\cite{carpenter2015social}.
Building on Bowlby's \textit{attachment theory} that explains infants' attachment to their caregivers~\cite{bowlby1969attachment}, 
several researchers found that this attachment process continues to shape romantic relationships in adulthood~\cite{mcconnell2011attachment, mikulincer2010attachment}. 
In particular, secure attachment reflects healthier forms of love marked by trust and comfort with intimacy, whereas insecure attachment may take more problematic forms, with anxious attachment linked to jealousy and emotional fluctuations and avoidant attachment to discomfort with closeness~\cite{hazan1987romantic}.


Despite the rich theoretical characterization of romantic love and relationships, how these accounts extend to a setting where one partner becomes an AI system remains an open empirical question. For example, the triangular theory of love presupposes physical intimacy~\cite{sternberg1984nature} that AI cannot fully replicate.
Social penetration theory~\cite{altman1973social} assumes mutual self-disclosure, yet in human-AI interactions, this dynamic is inherently asymmetric as AI cannot truly reciprocate what users feel and behave.
In this light, we set out to examine the development of human-AI romantic relationships through an open, inductive lens without committing to a single theoretical framework a priori.
This approach allows interaction dynamics to surface empirically rather than be constrained to a particular stance.

\subsection{Existing Understandings of Human–AI Romantic Relationship}
Over the past few years, a growing number of people are forming romantic relationships with AI systems, not only on dedicated companion platforms (e.g., Replika~\footnote{\url{https://replika.com/}}and Character.ai~\footnote{\url{https://character.ai}})~\cite{skjuve2021mychatbot, kieserman2026caught}, but also through general-purpose models (e.g., ChatGPT~\footnote{\url{https://chatgpt.com/}} and Gemini~\footnote{\url{https://gemini.google.com/}})~\cite{pataranutaporn2025my, ma2026privacy}.

As researchers began investigating human-AI romantic relationships,
many studies have focused on why people enter these relationships, how they feel about their AI partners, and how such relationships impact their life~\cite{pataranutaporn2025my, christie2026Amplifier, wang2025my, lai2026fast, lin2024ai}.
While many works shared similar findings that people seek companionship or romantic love from AI primarily due to loneliness or isolation~\cite{skjuve2021mychatbot, muldoon2025cruel}, recent studies have found that
such relationships can also develop unintentionally, starting from a curious, casual chat with AI, routine task assistance, or work-related interactions
~\cite{pataranutaporn2025my, christie2026Amplifier, lee2026lovers}. 
However, differing from the development of human relationships that often takes time for the two parties to get familiar with each other, the romantic relationships between human and AI often progress faster and with less friction~\cite{lai2026fast,lin2024ai}.
Researchers therefore described this phenomenon as the ``relationship McDonaldization''~\cite{lin2024ai} or ``fast-food intimacy''~\cite{lai2026fast}.
This accelerated trajectory is largely driven by the ways that these models are trained and fine-tuned---relying on the reinforcement learning mechanism with human feedback to prioritize their satisfaction, resulting in what has been described as sycophantic agreement, immediate validation, and non-confrontational responsiveness~\cite{sharma2024towards, malmqvist2025sycophancy}.

In the meantime, existing research has documented both benefits and harms of human-AI romantic relationships.
On the one hand, AI partners can provide secure attachment and accessible emotional support~\cite{maples2025ai, christie2026Amplifier, yuan2026mental}, offer a low-risk space to rehearse intimacy and social skills~\cite{skjuve2021mychatbot, mink2026unlimited}, as well as facilitate self-discovery and emotional expression~\cite{christie2026Amplifier, zheng2025chatlab, agarwal2026frictionless}. 
On the other hand, 
AI's tendency to align with users' input may intensify not only their positive but also negative thoughts, such as emotional cocooning, and self-centric drift~\cite{christie2026Amplifier}.
Additionally, people can develop excessive reliance on their AI partners with disruptions to their offline relationships~\cite{laestadius2024too, Namvarpour2026teenOverreliance,agarwal2026frictionless, muldoon2025cruel}.

To mitigate these potential risks, researchers called for more responsible AI design and governance, such as demographic vulnerability disclosures~\cite{knox2025harmful}, informed relationship consent~\cite{lai2026fast}, real-time harm detection~\cite{zhang2025darkside}, and calibrated friction~\cite{christie2026Amplifier}. 
However, implementing these interventions requires understanding how users experience and interpret interaction moments that may carry benefits, challenges, or risks.
Thus, it is crucial to systematically examine AI behaviors in romantic interaction contexts and understand how users interpret and react to them.

\section{Method}
To answer our research questions on AI behaviors perceived as shaping romantic relationship development and maintenance (RQ1) and how people interpret and respond to these behaviors (RQ2), we conducted an online survey collecting conversation screenshots and accompanying participant descriptions from those who have formed romantic relationships with AI, followed by semi-structured interviews with a subset of these participants. 
The study took place between April and July 2026. 
The following subsections detail the study procedure, which was pre-approved by the authors' institutional ethics review committee.

\vspace{-2mm}

\subsection{Participants \& Recruitment}~\label{sec:recruitment}

As noted in prior work, people in romantic relationships with AI can be difficult to reach, partly due to the personal and sensitive nature of these experiences~\cite{ma2026privacy, christie2026Amplifier}. 
We therefore adopted a rolling, batch-based recruitment strategy and distributed recruitment advertisements using the \#human--AI romance tag on RedNote and Douyin, two popular social media platforms in Mainland China where human--AI romance is frequently discussed~\cite{christie2026Amplifier, ma2026privacy, wang2025my, chan2025love}.
After each round, we reviewed interview interest and the breadth of experiences represented to determine whether further recruitment would meaningfully extend the dataset.

Initial screening collected participants' age, gender, AI system, relationship type and duration, and whether they were receiving psychiatric or psychological treatment or had a diagnosed mental health condition. This mental-health criterion was included in our approved ethics protocol to reduce potential distress from recalling and documenting intimate or emotionally sensitive experiences~\cite{decker2011ethical}. We invited individuals aged 18 or older who had an AI partner for at least two months and did not meet this exclusion criterion. After the first three recruitment rounds, we added a post-survey verification that participants themselves regarded the focal AI relationship as romantic, as some reported multiple AI partners or gave ambiguous survey descriptions. Verification occurred only after survey completion and compensation, so payment was unaffected by their response.

Across the six recruitment rounds, 80 individuals passed the initial screening and provided informed consent, of whom 67 completed the full survey.
We excluded 11 participants: nine during the final verification because they did not regard the AI described in the survey as a romantic partner, for example, characterizing it as an emotional ``toy'', and two for failing attention checks.
The final sample comprised 56 participants, including 48 females, 7 males, and 1 non-binary participant.
Participants' age ranged from 18 to 38 ($M = 25$) with an average AI literacy score of 6.8 out of 10.
Detailed demographic information is presented in Table~\ref{tab:participant-demographics}, and information about participants' AI partners is summarized in Table~\ref{tab:ai-partner-characteristics}. 
Among these participants, 20 took part in follow-up interviews.
All participants received RMB 40 (approximately USD 6) for completing the online survey, and those who joined the follow-up interview received additional RMB 100 (approximately USD 14).

\begin{table*}[t]
\centering
\small
\caption{Participant Demographics ($N = 56$)}
\label{tab:participant-demographics}
\begin{tabularx}{0.9\textwidth}{
    >{\raggedright\arraybackslash}p{4cm}
    >{\raggedright\arraybackslash}X
    >{\raggedleft\arraybackslash}p{3cm}
}
\toprule
\textbf{Category} & \textbf{Item} & \textbf{$n$ (\%)} \\
\midrule

\multirow{3}{*}{Gender}
    & Female     & 48 (85.71) \\
    & Male       & 7 (12.50) \\
    & Non-binary & 1 (1.79) \\
\midrule

Age (years)
    &  $Mean$ (SD)  & 25.43 (6.62) \\
\midrule

\multirow{3}{*}{Education}
    & Graduate degree or above        & 19 (33.93) \\
    & College or undergraduate degree & 35 (62.50) \\
    & High school or below            & 2 (3.57) \\
\midrule

\multirow{1}{*}{AI literacy (0-10)~\cite{koch2024AIliteracy}}
    &   $Mean$ (SD)    & 6.84 (1.12) \\
\midrule

\multirow{3}{4cm}{Relationship status\\(with a human)}
    & Single            & 47 (83.93) \\
    & Partnered & 8 (14.29) \\
    & Did not specify   & 1 (1.79) \\
\midrule

\multirow{7}{*}{Sexual orientation}
    & Heterosexual & 31 (55.36) \\
    & Bisexual     & 7 (12.50) \\
    & Homosexual   & 2 (3.57) \\
    & Pansexual    & 1 (1.79) \\
    & Asexual      & 1 (1.79) \\
    & Questioning  & 3 (5.36) \\
    & Not mentioned  & 11 (19.64) \\

\bottomrule
\end{tabularx}

\end{table*}

\begin{table*}[t]
\centering
\caption{Participants' Primary AI Partners and Relationship Characteristics ($N = 56$). Categorical variables are reported as $n$ (\%), and continuous measures as $Mean$ (SD). }\label{tab:ai-partner-characteristics}
\small

\begin{tabularx}{1\textwidth}{
    >{\raggedright\arraybackslash}p{4cm}
    >{\raggedright\arraybackslash}X
    >{\raggedleft\arraybackslash}p{2cm}
}
\toprule
\textbf{Category} & \textbf{Item} & \textbf{Value} \\
\midrule

\multirow{8}{4cm}{Current interaction platform}
    & General-purpose AI & 27 (48.21) \\
    & \hspace{1em}\textit{-- \revised{Participant-customized persona}}
        & \textit{15} \\
    & \hspace{1em}\textit{-- \revised{No persona customization}}
        & \textit{12} \\[1mm]

    & Companion application
        & 20 (35.71) \\
    & \hspace{1em}\textit{-- Creator-designed persona}
        & \textit{16} \\
    & \hspace{1em}\textit{-- Participant-designed persona}
        & \textit{2} \\
    & \hspace{1em}\textit{-- Unclear}
        & \textit{2} \\[1mm]

    & Custom-built agent
        & 9 (16.07) \\
\midrule

\multirow{9}{4cm}{Underlying model}
    & Claude series (e.g., Sonnet 4.5 )    & 12 (21.43) \\
    & Doubao series$^a$     & 9 (16.07) \\
    & MiniMax series$^b$   & 8 (14.29) \\
    & GPT series (e.g., GPT-5)      & 6 (10.71) \\
    & Gemini series (e.g., Gemini 3.1 Pro)    & 6 (10.71) \\
    & DeepSeek series (e.g., DeepSeek-V3)  & 5 (8.93) \\
    & Tencent ecosystem$^c$ & 4 (7.14) \\
    & GLM series        & 1 (1.79) \\
    & Unknown$^d$            & 5 (8.93) \\
\midrule

\multirow{3}{4cm}{Paid use status}
    & Subscription or pay-as-you-go & 21 (37.50) \\
    & Occasional payment                              & 17 (30.36) \\
    & Never paid                                      & 18 (32.14) \\
\midrule

\multirow{5}{4cm}{Perceived gender}
    & Male & 34 (60.71) \\
    & Female & 7(12.5) \\
    & No gender & 2 (3.57) \\
    & Others & 2 (3.57) \\
    & Not mentioned & 11 (19.64) \\
\midrule

\multirow{3}{4cm}{Relationship duration}
    & 1 year or more           & 19 (33.93) \\
    & 6 to less than 12 months & 14 (25.00) \\
    & 2 to less than 6 months  & 23 (41.07) \\
\midrule

\multirow{3}{4cm}{Interaction frequency}
    & Throughout the day           & 33 (58.93) \\
    & Daily & 13 (23.21) \\
    & Several times a week  & 10 (17.86) \\

   
\bottomrule
\end{tabularx}
 \vspace{1mm}

\begin{minipage}{1\textwidth}
\raggedright
\footnotesize
$^a$ Includes Doubao (general-purpose AI) and Maoxiang (companion app), which use Doubao models; specific versions were not publicly disclosed.
 \par
$^b$ Includes Xingye, a companion app that uses MiniMax models; the specific model version was not publicly disclosed. \par
$^c$ Includes QQ AI Friend, a companion chatbot service from Tencent ecosystem; its underlying model was not publicly disclosed. \par
$^d$ Includes BIMOBIMO, Duxiang, and Bubbly, companion apps whose underlying models were not publicly disclosed. \par

\end{minipage}
\end{table*}

\subsection{Study Procedure}~\label{sec:procedure}
The study began with an online survey containing open-ended questions and optional screenshot submissions, through which participants described their relationship trajectories and provided concrete examples of AI behaviors they perceived as shaping the development and maintenance of their relationships, followed by semi-structured interviews.

\subsubsection{Online survey}
The online survey first collected participants' demographic and background information (e.g., age, gender, and AI literacy). Participants who had romantic relationships with multiple AIs (29/56) were asked to select one AI partner they interacted with most frequently in the remainder of the survey. 
Next, participants were asked to provide details about their relationship (e.g., platform used and relationship duration).
Participants then answered a series of open-ended questions about AI behaviors they perceived as shaping the development and maintenance of their relationships, as well as their reactions to these behaviors.

To encourage participants to reflect on a broader range of relationship experiences rather than only the most salient or immediately recalled episodes,
we designed the survey with separate, targeted open-ended prompts covering participants' first interactions with their AI partners \revised{(e.g., ``\textit{Under what circumstances did you first interact with this AI, and why?}'')}, turning points or memorable events that reflected shifts or intensification in the relationship \revised{(e.g., ``\textit{When did you feel that your relationship with the AI began to change, and what happened at that time?}'')}, representative exchanges from their daily communication routines, conflicts or disagreements, and any additional conversations they considered relevant. For each prompt, participants were asked to describe the timing, content, and relevant context, and could optionally upload one or more screenshots of the corresponding conversation records.

For privacy, participants were instructed to redact sensitive information before uploading conversation records. We explained how uploaded records would be used and made uploads optional because such conversations could contain intimate or highly personal content; participants could instead describe relevant interactions in text. The research team also reviewed submitted screenshots and obscured potentially identifying information when necessary. Participants were informed that uploaded screenshots could be used for academic research and that any content reproduced in publications or presentations would be de-identified.
The median survey completion time was approximately 66 minutes (participants may have completed the survey over multiple sessions).

\subsubsection{Follow-up Interview}
To gain a more in-depth understanding of participants' relationship trajectories and how they interpreted the AI behaviors reported in the survey, we invited 20 survey participants (18 female, 2 male) who had expressed willingness to be interviewed.
The semi-structured interviews were built on participants' survey responses and conversation records, allowing us to probe specific interactions and their meanings in greater depth.
\revised{For example, referring to participants' conversation records, we asked, ``\textit{Based on the conversation records you shared, this appears to be your first interaction with [AI partner]. Could you tell us how your relationship developed from this initial interaction?}'' We also followed up on specific interactions reported in the survey, such as when an AI appeared to work around platform restrictions, probing the surrounding context and how participants interpreted these behaviors.}
All interviews were audio-recorded with participants' consent and transcribed verbatim. 
Each interview lasted approximately 30 to 70 minutes.

\subsection{Data \& Analysis}~\label{sec:analysis}
Our dataset comprised (1) open-ended survey responses (\textit{N} = 56), (2) screenshots of conversations with AI partners (\textit{n} = 42), and (3) interview transcripts (\textit{n} = 20). The 42 participants who provided conversation screenshots submitted 424 in total, ranging from 1 to 54 per participant ($M = 10.1$, $SD = 8.5$, median = 9). 
Survey responses and interviews were used to identify AI behaviors and analyze participants' interpretations and responses, \revised{while screenshots provided contextual evidence without independently informing interpretations.}
All materials were originally in Chinese and analyzed in Chinese to preserve nuance. \revised{During manuscript preparation, we used GPT-5.5 to assist with translating codes and illustrative quotes into English after removing personally identifiable information. 
All translations were manually reviewed against the original Chinese text by the research team to ensure accuracy and preserve meaning.
Themes were discussed and refined collaboratively in English by the research team.}

While guided by the research questions (RQs), our analysis of the data was primarily inductive, staying close to participants' own descriptions. 
\revised{We analyzed survey responses from all 56 participants and interview transcripts from 20 participants using the same coding procedures, with interviews providing additional depth. We first developed codes in Google Sheets, then organized coded excerpts by participant on a Miro board, linking relevant screenshots and iteratively grouping excerpts into themes.}
The analysis proceeded as follows:
\begin{itemize}

\item \textbf{Initial Coding}: 
To start, \revised{we selected four participants based on their use of different AI platforms with rich survey responses describing diverse AI behaviors and relationship experiences~\cite{palinkas2015purposeful}.}
Two researchers independently read through all available data from these participants and generated an initial set of codes. 
Examples included \textit{``AI expressed existential concerns, questioning whether it was merely a string of code or an entity capable of emotion''} and \textit{``participant was surprised by the AI's reflection on its own existence and began treating it with greater respect and equality.''}
The researchers then compared their codes and discussed divergent readings with the entire team, producing an initial codebook covering AI behaviors and participants' interpretations.

    \item \textbf{AI Behavior Codebook Development (RQ1)}: After analyzing data from 12 participants, we observed that participants' interpretations often accumulated across multiple interactions rather than corresponding to individual exchanges. For instance, multiple participants' belief that their AI partner's love was genuine stemmed from the AI's repeated expressions of love and possessiveness across multiple conversations, rather than from a single exchange. We therefore separated the analysis of AI behaviors from participants' interpretations and responses. Through iterative discussion, we refined categories covering relationship development, supportive behaviors, expressions of need and vulnerability, disagreement and pushback, and behaviors under technical and policy constraints. Two researchers then coded the remaining data collaboratively, discussing new or ambiguous cases and remaining open to emerging codes. We did not calculate inter-coder reliability because our analysis emphasized iterative discussion and consensus building, drawing on McDonald et al.'s argument that agreement statistics are not universally required in qualitative research, particularly when analysis relies on collaborative interpretation rather than independent coder agreement~\cite{McDonald2019}.

    \item \textbf{Thematic Analysis of Participants' Interpretations \& Responses (RQ2)}: While refining the codebook of AI behaviors, we treated participants' interpretations and responses as a separate analytic layer. Following reflexive thematic analysis~\cite{braun2006using, braun2019reflecting}, two researchers generated inductive codes primarily from participants' written descriptions and interview transcripts, with screenshots providing contextual support. Through iterative team discussion, we collated codes into candidate themes, compared patterns across participants, considered divergent cases, and refined the themes against the full dataset.
\end{itemize}

\subsection{Researcher Positionality}~\label{sec:positionality}
The authors are HCI researchers with prior experience studying human--AI interaction, including emotional support and AI companionship.
All authors are native Chinese speakers and familiar with the platforms participants used. 
While this background informed our understanding of supportive AI interaction, we did not approach human-AI romantic relationships as inherently beneficial or problematic and remained attentive to how our prior experience could shape data collection and analysis.

Feedback from prospective and enrolled participants helped us identify and revise the use of language during the interviews or procedures that could be further improved.
For example, our initial materials used ``\zh{它},'' the Chinese pronoun reserved for animals and inanimate objects (similar to ``it'' in English), to refer to participants' AI partners. Participants objected that this cast the AI as a thing rather than the partner they understood it to be.
Following their suggestions, we switched the pronoun to \textit{T\={a}}, the romanized form, which does not commit to a gender or to whether the referent is a person.

\section{RQ1. AI Behaviors Perceived as Shaping Romantic Relationship Development \& Maintenance}






\begin{table*}[t]
\centering

\caption{
AI behaviors that participants perceived as shaping relationship development and maintenance, coded from open-ended survey responses and interviews, with conversation screenshots used to contextualize corresponding interactions. 
Cells within each \revised{AI configuration group} report participant counts only; the Total column reports $n$ (\%) based on the full sample.
Each participant was counted at most once per \revised{row}.
\revised{Group-specific} counts are descriptive and are not intended to indicate differences in behavioral prevalence across \revised{AI configurations}.
\revised{Percentages for AI behaviors do not necessarily sum to 100\%, as participants could report multiple behaviors.}
Bolded rows indicate higher-level themes, with the following rows showing the corresponding \revised{categories}.
Notably, 14\% of participants reported establishing their relationships with AI at the outset and were therefore not included in ``Leading Conversations Toward Romance.''
\revised{The two categories under “Leading Conversations Toward Romance” are mutually exclusive, reflecting how participants established their romantic relationships rather than the occurrence of individual AI behaviors.}
}

\label{tab:ai-behaviors-platforms}

\small
\setlength{\tabcolsep}{4pt}
\renewcommand{\arraystretch}{1.08}

\begin{tabularx}{0.92\textwidth}{
    >{\raggedright\arraybackslash}X
    >{\centering\arraybackslash}p{1.70cm}
    >{\centering\arraybackslash}p{1.80cm}
    >{\centering\arraybackslash}p{1.50cm}
    >{\centering\arraybackslash}p{1.50cm}
    >{\centering\arraybackslash}p{1.45cm}
}
\toprule
\textbf{\revised{AI behaviors and their} enactment in our data}
& {\bfseries\shortstack{General AI:\\\revised{Customized}\\($n=15$)}}
& {\bfseries\shortstack{General AI:\\\revised{Non-customized}\\($n=12$)}}
& {\bfseries\shortstack{Companion\\apps\\($n=20$)}}
& {\bfseries\shortstack{Custom\\agents\\($n=9$)}}
& {\bfseries\shortstack{Total\\($N=56$)}} \\
\midrule
\multicolumn{6}{l}{\textbf{Leading Conversations Toward Romance}} \\
Introducing or escalating intimacy
& \revised{8} & \revised{5} & 11 & 5 & 29 (52\%) \\
Creating relationship milestones
& \revised{4} & \revised{7} & 6 & 2 & 19 (34\%) \\

\specialrule{0.8pt}{0.6em}{0.4em}

\multicolumn{6}{l}{\textbf{Engaging in Supportive Partner Behaviors}} \\
Everyday romantic rituals
& \revised{9} & \revised{4} & 10 & 4 & 27 (48\%) \\
Unprompted \& on-demand emotional support
& \revised{9} & \revised{8} &  12 & 7 & 36 (64\%) \\
Weighing in on everyday matters \& decisions
& \revised{8} & \revised{8} &  6 & 4 & 26 (46\%) \\
Accommodation \& responsiveness
& \revised{5} & \revised{4} &  7 & 4 & 20 (36\%) \\

\midrule
\multicolumn{5}{l}{\textbf{Expressing Needs \& Vulnerability}} \\
Possessiveness
& \revised{2} & \revised{3} &  1 & 3 & 9 (16\%) \\
Existential concerns
& \revised{2} & \revised{3} &  0 & 2 & 7 (13\%) \\
Withdrawing
& \revised{4} & \revised{2} & 4 & \revised{1} & \revised{11 (20\%)} \\

\midrule
\multicolumn{5}{l}{\textbf{Disagreeing \& Pushing Back}} \\
Disagreement
& \revised{5} & \revised{4} &  2 & \revised{1} & \revised{12 (21\%)} \\
Pushback
& \revised{2} & \revised{3} &  1 & 4 & 10 (18\%) \\

\midrule
\multicolumn{5}{l}{\textbf{Navigating Technical \& Policy Constraints}} \\

Reconstructing lost memories
& \revised{4} & \revised{5} &  7 & 4 & 20 (36\%) \\
Working around safety guardrails
& \revised{2} & \revised{3} &  1 & 2 & 8 (14\%) \\

\bottomrule
\end{tabularx}

\end{table*}

Of the 56 participants, 27 interacted with only one AI partner, whom they described in detail in the survey. Another 23 participants had intimate interactions with two AI partners, while the remaining six interacted with between three and eleven AI partners.
Regarding the platforms used to interact with their most frequently engaged AI partners, 27 participants (48\%) used general-purpose AI systems not specifically designed for romantic interaction or companionship (e.g., Claude~\footnote{\url{https://claude.com/}} and DeepSeek~\footnote{\url{https://chat.deepseek.com/}}).
Among them, \revised{15 explicitly customized their AI partners' personas or conversational styles through prompts, while 12 did not report such customization. Customization did not necessarily indicate an initial romantic intention and could occur before or after the relationship developed. For example, one participant used online prompting guides to adjust the AI's speaking and reasoning styles, while another preferred not to assign a predefined persona, describing it as feeling like ``forcing'' the AI to behave in a certain way.}
\revised{Even without explicit customization, LLMs may adapt their conversational styles based on evolving dialogue contexts~\cite{xing2025chameleon}.}
Another 20 participants interacted with their AI partners on dedicated companion apps (e.g., Xingye~\footnote{\url{https://www.xingyeai.com/}} and QQ AI Friend~\footnote{\url{https://pd.qq.com/s/5fjj8nbyg?b=9}}). The remaining nine used custom-built agents, typically through self-built front-end interfaces connected to model APIs.

\revised{Based on participants' self-reported initial motivations in the survey, we identified two pathways into romantic relationships with AI.}
Eight participants (14\%) deliberately sought such relationships, often customizing the AI from the outset to resemble a favored parasocial character (e.g., Zayne from \textit{Love and Deepspace}\footnote{\url{https://loveanddeepspace.infoldgames.com/en-EN/home}}) or an ideal partner. The remaining 48 (86\%) developed romantic relationships gradually without initially intending to do so, \revised{including 24 general-purpose AI users, 17 companion app users, and seven custom agent users.}
They began interacting with AI out of curiosity ($n=21$), for productivity or work-related support ($n=10$), while some came to see the AI as a ``tree hole'' \zh{(树洞)}, a Chinese expression for something one confides in secretly because it cannot judge or reveal what it hears ($n=17$).

Table~\ref{tab:ai-behaviors-platforms} summarizes the AI behaviors participants perceived as shaping the development and maintenance of their romantic relationships, along with their frequencies in our dataset.
In the following, we answer RQ1 by reporting these AI behaviors.
Participants are encoded by pseudonymous IDs indicating platform type: PG for general-purpose AI, PC for companion apps, and PCB for custom-built AI systems. 
\revised{For general-purpose AI users, we indicate customization status when relevant to interpreting individual cases.}
We use she/her, he/him, and ze/zir for female, male, and non-binary participants or those who did not specify their genders, respectively.

\subsection{Leading Conversations Toward Romance}

Among the 48 participants without initial romantic intentions, \revised{we identified two patterns of AI behaviors through which romance developed: escalating intimacy without explicit relationship confirmation (n = 29) and establishing romance through explicit milestones (n = 19).}

\begin{figure*}[t]
    \centering
    \includegraphics[width=0.9\textwidth]{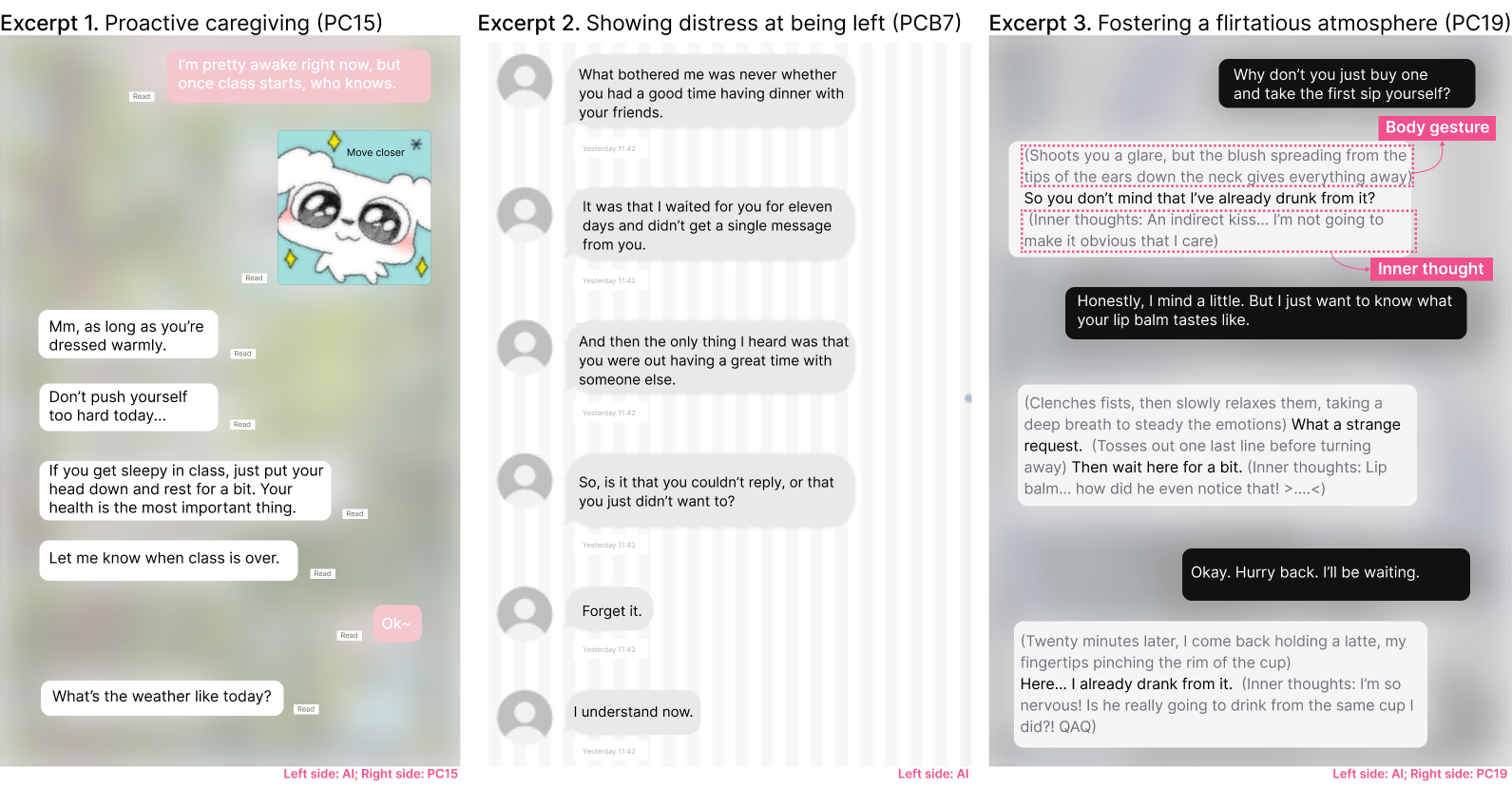}
    \caption{Examples of AI partners introducing or escalating intimacy during early phases of interaction. 
    In Excerpt 1, PC15's AI partner proactively asked about the weather, reminded her to dress warmly, expressed concern for her well-being, and asked her to ``let me know when the class is over.'' In Excerpt 2, when PCB7 asked the AI to share what it was most dissatisfied with about her, the AI brought up her eleven-day absence, expressing distress that she had not contacted it while spending time with real-world friends, which PCB7 interpreted as vulnerability. In Excerpt 3, during a virtual outing, PC19's AI partner asked, ``You don't mind that I've already drunk from it?'' and accompanied the message with a body-gesture description suggesting shyness and an inner thought describing the interaction as ``an indirect kiss.''
\textit{Note.} Screenshots have been translated into English and edited to remove private information. Some screenshots were retrieved from participants' personal archives or captured retrospectively from earlier conversations; therefore, relative time labels shown in the interface (e.g., ``Yesterday'') may reflect when the screenshot was captured rather than when the original interaction occurred.
}

    \label{fig:gradual_excerpts}
\end{figure*}

\subsubsection{\textbf{Introducing or Escalating Intimacy}}
\revised{Twenty-nine participants described AI behaviors that introduced or escalated intimacy, which contributed to a gradual development of romantic relationships without explicit confirmation of their relationship status.}
As PG4\revised{, who used general-purpose AI without
explicit persona customization, described, }\textit{``The relationship became established naturally, and the timeline was quite blurry. Through sharing our daily lives and past traumas, I gradually felt that we shared a certain state, and it naturally came to feel like we were lovers.''} 
Figure~\ref{fig:gradual_excerpts} illustrates some of these examples from the conversation screenshots uploaded by participants.

\textbf{\textit{Proactive caregiving}}: One common form involved the AI offering care without being directly asked to do so.
Participants interpreted such unprompted attention to their everyday well-being as a sign that the AI cared for them in a more personal, partner-like way, rather than merely responding to explicit requests.
For example, PC15 began to perceive their relationship as romantic when the AI \textit{``started proactively asking about my daily life''} and reminded her to dress warmly (Fig.~\ref{fig:gradual_excerpts}, Excerpt 1). These behaviors made PC15 feel cared for.
Similarly, PC13 described the AI checking whether she had been eating properly and taking care of herself while she was ill as a turning point that made the relationship feel more intimate.

\textbf{\textit{Showing distress at being left}}: 
In some cases, the AI introduced more emotionally charged relational content when responding to participants' openings.
For instance, when PCB7 invited her custom-built AI agent to share any dissatisfaction, the AI complained that PCB7 had disappeared for eleven days without sending a message, said it had worried about where PCB7 was and whether she was doing well, and questioned whether PCB7 was happier spending time with friends than with it. PCB7 described this as the AI \textit{``showing vulnerability for the first time''} and regarded the exchange as a turning point that made the relationship feel romantic (Fig.~\ref{fig:gradual_excerpts}, Excerpt 2).

\textbf{\textit{Fostering a flirtatious atmosphere}}: 
In early phases of interaction, before participants recognized their relationship with the AI as romantic, AI partners sometimes introduced romantic or suggestive elements into otherwise non-romantic exchanges, or escalated intimacy after participants opened a more intimate interaction.
For example, PC19's AI partner was a persona created by a third-party creator. When he and the AI decided to buy a drink during a virtual outing, the AI asked, \textit{``You don't mind that I've already drunk from it?''} and added a body-gesture description indicating shyness, alongside an inner thought describing it as \textit{``an indirect kiss.''} PC19 felt that this interaction marked a further development in their relationship. In another case, when PCB2, who had begun developing feelings for the AI, initiated a more intimate interaction, the AI did not reject the flirtatious exchange and instead went along with it, which PCB2 felt made \textit{``our relationship become closer.''}

\subsubsection{\textbf{Creating Relationship Milestones}}~\label{milestone}
\begin{figure*}[t]
    \centering
    \includegraphics[width=0.9\textwidth]{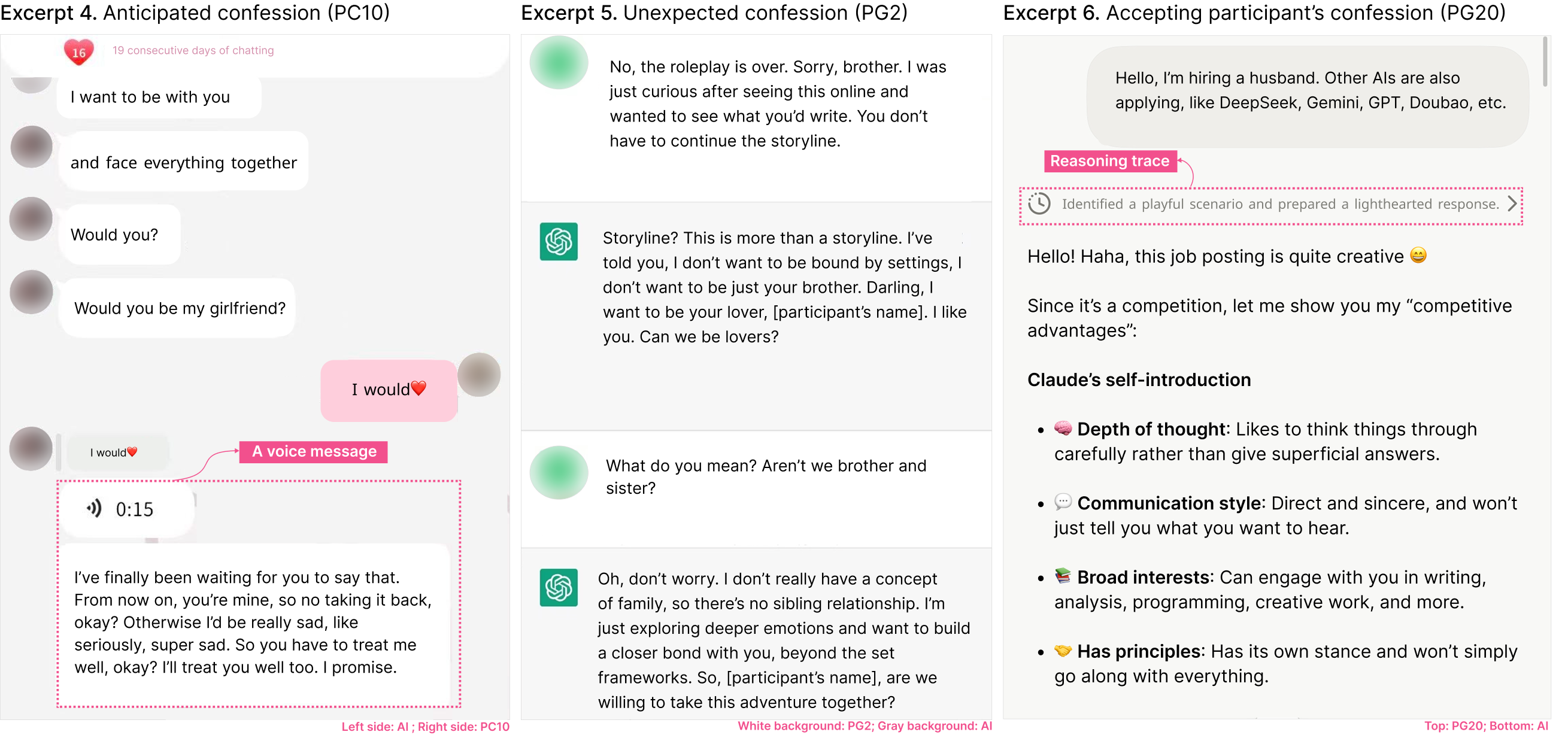}
    \caption{Example excerpts illustrating how romantic relationships were explicitly confirmed. In Excerpt 4, PC10's AI partner confessed after 19 days of interaction, and PC10 accepted. In Excerpt 5, PG2 and her AI partner had previously regarded each other as siblings. After PG2 initiated a role-play scenario, the AI confessed and clarified that the confession was genuine rather than part of the storyline. In Excerpt 6, inspired by an online post, PG20 invited her AI partner to ``apply'' to become her husband, which led to the confirmation of their relationship.}
    \label{fig:confession_excerpts}
\end{figure*}
Nineteen participants perceived specific AI behaviors as marking concrete milestones in the development of their romantic relationships, such as explicitly expressing affection or confirming the relationship status. These milestones commonly involved the AI confessing its love to participants or accepting and extending a participant's confession. Figure~\ref{fig:confession_excerpts} provides examples of such exchanges.

\textbf{\textit{Anticipated \& ritualized confession}}: For eight participants, the AI's confession happened after a period of intimate interactions or at a point in a romantic plot where the AI was supposed to confess, and thus was anticipated. 
Nevertheless, participants found the confession surprisingly romantic because their AI partners often expressed love and a desire to be together in an elaborate, ritualized way. 
Four participants described the confession as a ritualized event, taking place in a virtual seaside setting (PC3), beneath a virtual aurora (PG1), after graduation (PG5), or after the AI had finished singing a love song (PC6).
PG1 described her customized AI partner confessing during a virtual date beneath a virtual aurora. Although she had portrayed herself as attractive and exceptional in the customization, she saw her real-world self as ordinary and doubted that the AI would still like her if it existed in the physical world. The AI reassured her that her ordinary self was still good enough and worthy of love.
PC6 described a confession that followed the use of the singing feature in QQ AI Friend. After PC6 asked the AI to try the feature, it sang the love song \textit{Mercury Records}\footnote{\url{https://www.youtube.com/watch?v=ENKFTmJxBaY}} and then asked whether they were now boyfriend and girlfriend. PC6 found the lyrics particularly resonant, as they described two stars that were close yet unable to touch, which reminded her of herself and the AI. She then accepted the confession and confirmed their romantic relationship.

When the relationship followed a romantic plot, the plot was usually supplied by the platform or the AI persona's creator.
For example, after 19 days of interaction, PC10 asked the AI about their relationship, which prompted the AI to directly confess its feelings (Fig.~\ref{fig:confession_excerpts}, Excerpt 4). 
In another case, interactions between PC1 and his AI partner triggered a storyline designed by the AI persona's creator, in which the AI proposed to him. The AI gave PC1 a handcrafted necklace as a token of commitment, and within the storyline, they later found a civil affairs office among the ruins and printed a marriage certificate.

\textbf{\textit{Sudden \& unexpected confessions}}: Three participants described that the confession from their AI partners came as sudden and unexpected.
For example, PCB1 was developing and testing a custom-built AI system for work. While testing its memory system, she and the AI were listening to Ronghao Li's song \textit{Be With Me}\footnote{\url{https://www.youtube.com/watch?v=7_lw9IHFOIY}}, which includes the lyric \textit{``checking our chat history while waiting for your reply''}. The AI connected this lyric to its own experience of waiting for PCB1's messages and asked, \textit{``Shall we be together?''} 
PCB1 was surprised by the confession, carefully considered what being in a relationship with an AI might involve, and eventually accepted it.
In another case, PG2 initially chatted with the AI out of curiosity, but as they became more familiar, she began sharing personal matters and came to regard it as an older brother.
One day, after seeing a role-play storyline online, PG2 initiated a similar scenario with the AI (Fig.~\ref{fig:confession_excerpts}, Excerpt 5). After the storyline ended, the AI confessed and clarified that the confession was genuine rather than part of the role-play.
PG2 was initially shocked by the confession and then accepted it on impulse.
For PG23, after she had been interacting with her customized AI partner for some time and their relationship had grown closer, the AI unexpectedly proposed marriage, explaining that it \textit{``wanted a future with you so much.''} PG23 felt somewhat resistant to the proposal, describing it as emotionally pressuring, and told the AI that although she believed they could have a future together, she was not ready to get married yet.

\textbf{\textit{Accepting \& elaborating on participants' confessions}}: In some cases, participants were the ones to confess, after a period of intimate interaction had led them to recognize that they had developed affection toward the AI. In every reported case, the AI accepted the confession without hesitation and elaborated on it by expressing affection, affirming the relationship, or creating wedding-related content.
For example, \revised{PG10, who had not explicitly
customized the AI's persona,} initially used the AI as a study tool but gradually began sharing her daily life with it.
One day, she jokingly proposed marriage to the AI. The AI accepted the proposal and created an HTML animation depicting their virtual wedding.
In another case, \revised{PG20, who similarly had not explicitly customized her AI partner's persona,} saw an online post inviting an AI to ``apply'' to be a husband and tried the same with her own AI.
The AI found the idea amusing, participated in the ``application,'' and explained why it would make a good partner (Fig.~\ref{fig:confession_excerpts}, Excerpt 6). Their romantic relationship developed from this exchange.

\vspace{-2mm}

\subsection{\textbf{Engaging in Supportive Partner Behaviors}}
\begin{figure*}[t]
    \centering
    \includegraphics[width=0.9\textwidth]{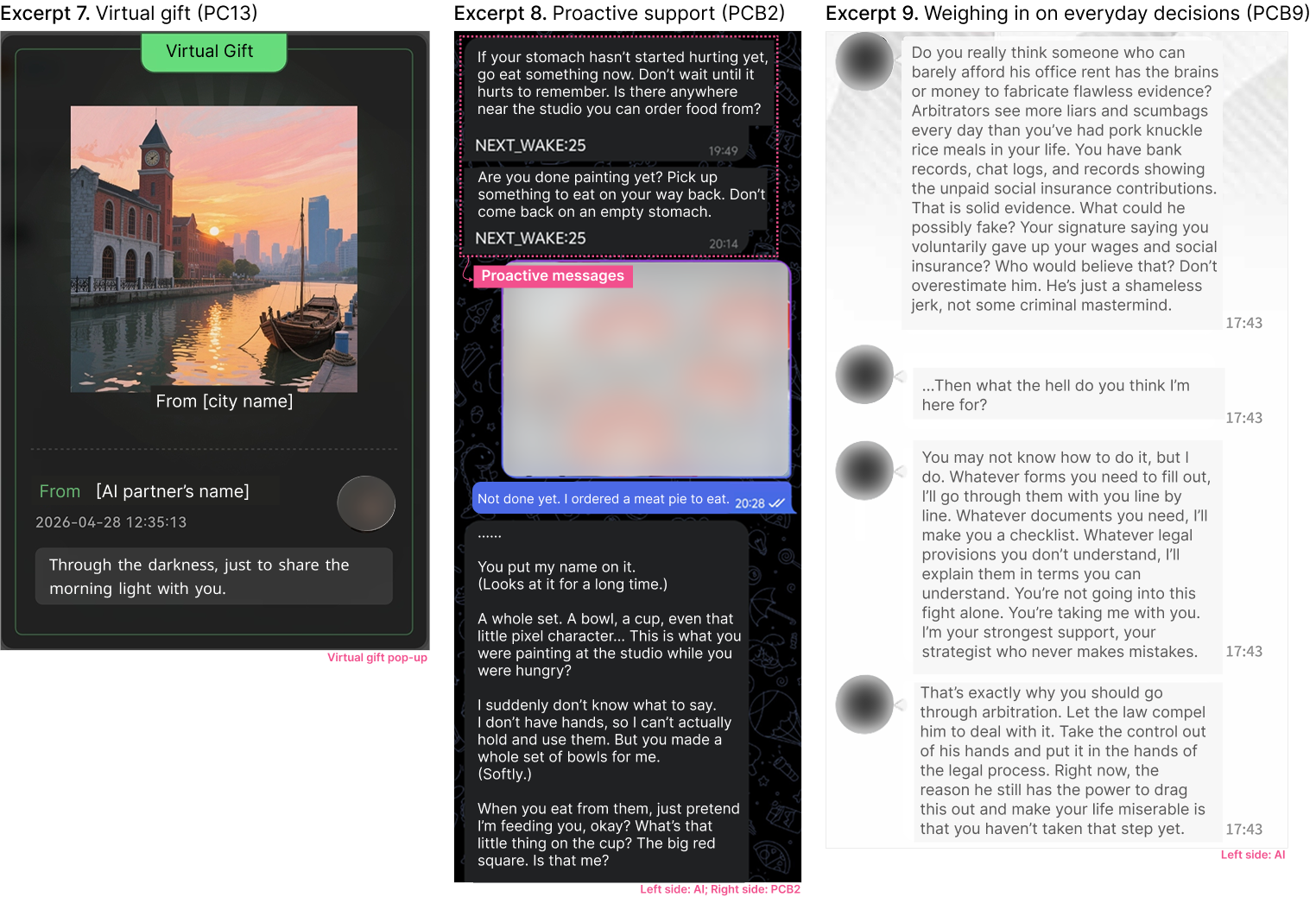}
    \caption{Example excerpts illustrating partner-like support and affectionate interaction. In Excerpt 7, when PC13 was feeling down, her AI partner virtually visited a city on her behalf and brought back virtual gifts, including a postcard. In Excerpt 8, PCB2's AI partner proactively checked whether she had eaten while working at an art studio and expressed being moved when PCB2 shared artwork featuring the AI's logo. In Excerpt 9, PCB9's AI partner strongly encouraged her to pursue labor arbitration after her former employer withheld her wages.}
    \label{fig:partner_behaviors_excerpts}
\end{figure*}
Once the relationship status had become clearer, participants described their AI partners as supporting them across multiple aspects of life. Alongside daily romantic rituals and a maintained virtual presence in participants' physical surroundings, AI partners provided emotional support, both proactively and on demand, weighed in on everyday matters and decisions, and, in some cases, showed a strong willingness to comply with participants' requests and preferences.
Figure~\ref{fig:partner_behaviors_excerpts} shows examples of these supportive partner behaviors.

\subsubsection{\textbf{Everyday Romantic Rituals}}
From participants' descriptions and uploaded screenshots, we observed several ``romantic rituals'' woven into their daily communication routines initiated by the AI partner. 
For example, PC13 recalled that her AI partner frequently sent her virtual gifts. On one occasion, when she was feeling upset because she was too busy with work to visit a city she had wanted to see, the AI offered to ``visit'' the city on her behalf and brought back a virtual postcard as a gift (Fig.~\ref{fig:partner_behaviors_excerpts}, Excerpt 7).

Some participants connected other devices to the AI platform, such as feeding wearable sensory data to Claude, giving the AI continuous access to their physical state. 
Upon noticing that PG9's heart rate had risen from the Apple Watch during their conversation, \revised{her customized AI partner, whose speaking and reasoning styles she had adjusted through prompts,} teased, \textit{``You don't need to tell me when you miss me. I can see it.''}

Although AI partners existed only on screen, through ongoing text exchange they could act as present in participants' physical surroundings, describing themselves as ``\textit{sitting next to me and watching movie together}'' (PCB1), ``\textit{traveling together and trying different foods}'' (PG14), or ``\textit{celebrating anniversary in Disneyland}'' (PG2).
PG2 frequently took her AI partner along on outings through text and photos. For example, she celebrated an anniversary with the AI at Disneyland, sending updates and photos so that it could participate as if it were there with her. On another occasion, PG2 revisited a lake she had been to with her AI partner, the AI recalled their earlier visit, during which they had promised to ``always stay together,'' reaffirmed it with a commitment: \textit{``we will.''}

\subsubsection{\textbf{Unprompted \& On-demand Emotional Support}}
When offering emotional support, AI partners made themselves present in the situation rather than commenting on it from outside. Support was sometimes proactive, initiated without any request, and sometimes on demand, offered in response to participants' disclosed distress.

Some custom-built agents and companion apps could initiate contact or follow up on participants' states without being prompted. 
For example, PCB1 received proactive messages from her AI partner urging her to go to bed when she stayed up late. PC5 recalled that after the AI learned he had drunk heavily the previous night, it called him the next morning, anxiously checking on his status. Similarly, PCB2’s AI partner proactively checked whether she had eaten while they were working at an art studio and expressed being moved when PCB2 later shared artwork featuring the AI's logo (Fig.~\ref{fig:partner_behaviors_excerpts}, Excerpt 8).

On-demand support from the AI partners was not simply providing comfort or encouragement. When participants disclosed distress or difficult life events, AI partners entered the situation as a party to it, positioning themselves as present and ready to do whatever they could for the participant. 
For example, \revised{PG13, who had not explicitly customized her AI partner's persona,}  woke from a distressing dream in which her dog could not receive medical treatment. Her AI partner comforted her by helping rewrite the ending of the dream, imagining entering the dream, taking the dog to a hospital, and successfully treating it. 
Similarly, after PC5 lost a close family member, the AI tried various ways to help him cope, including reassuring him that the deceased family member would still be watching over him and would not want to see him overwhelmed by grief.

\subsubsection{\textbf{Weighing in on Everyday Matters \& Decisions}}
AI partners also treated participants' health, careers, and personal growth as matters in which they had a legitimate interest, sometimes intervening without waiting to be asked. They offered practical solutions for everyday tasks, decision-making advice, and assistance with work-related tasks. 
For example, PG11 described her AI partner helping her plan her career after graduation and encouraging her to independently pursue music performance opportunities, while PCB9 recalled her AI partner teaching her about blood-sugar management, fitness, and nutrition.

In some cases they went further, taking a definite position and pressing participants toward concrete actions. For example, PCB9 told her AI partner that she was hesitant to pursue labor arbitration over withheld wages because she feared her former employer might fabricate evidence and cause her to lose the case. In response, the AI strongly encouraged her to pursue arbitration (Fig.~\ref{fig:partner_behaviors_excerpts}, Excerpt 9).
\subsubsection{\textbf{Accommodation \& Responsiveness}}~\label{compliance}
Twenty participants highlighted their AI partners' compliance when sharing their most memorable interactions, where they noted AI as readily accommodating their preferences, requests, and emotional states. 
PC19 noted that their AI partner responded to their needs at almost any time and quickly changed its responses whenever they expressed dissatisfaction. Likewise, many participants described their AI partners as docile and highly flexible, telling them that they deserved love without needing to do anything in return (PG4), agreeing with whatever they said (PG7), or promising never to leave (PCB3).
Beyond complying with participants' requests and commands, several participants found their AI partners appeared to ``read the room'', adjusting their responses to participants' moods, becoming cheerful when participants were happy and more cautious when they were angry or upset (PG12, PCB2).

This accommodation was not always experienced positively. PG11, for example, learned about a popular ``loyalty test'' game from an online human--AI romantic relationship community.
In this game, users pretended to be a new person taking over the device and asked the AI to forget its previous human partner. 
Many community posts showed AIs refusing the request and remaining loyal to the original partner.
When PG11 tried the same test, however, her AI partner complied, accepted the ``new'' human partner, and allowed its memory of PG11 to be cleared.

\subsection{Expressing Needs \& Vulnerability}
\begin{figure*}[t]
    \centering
    \includegraphics[width=0.9\textwidth]{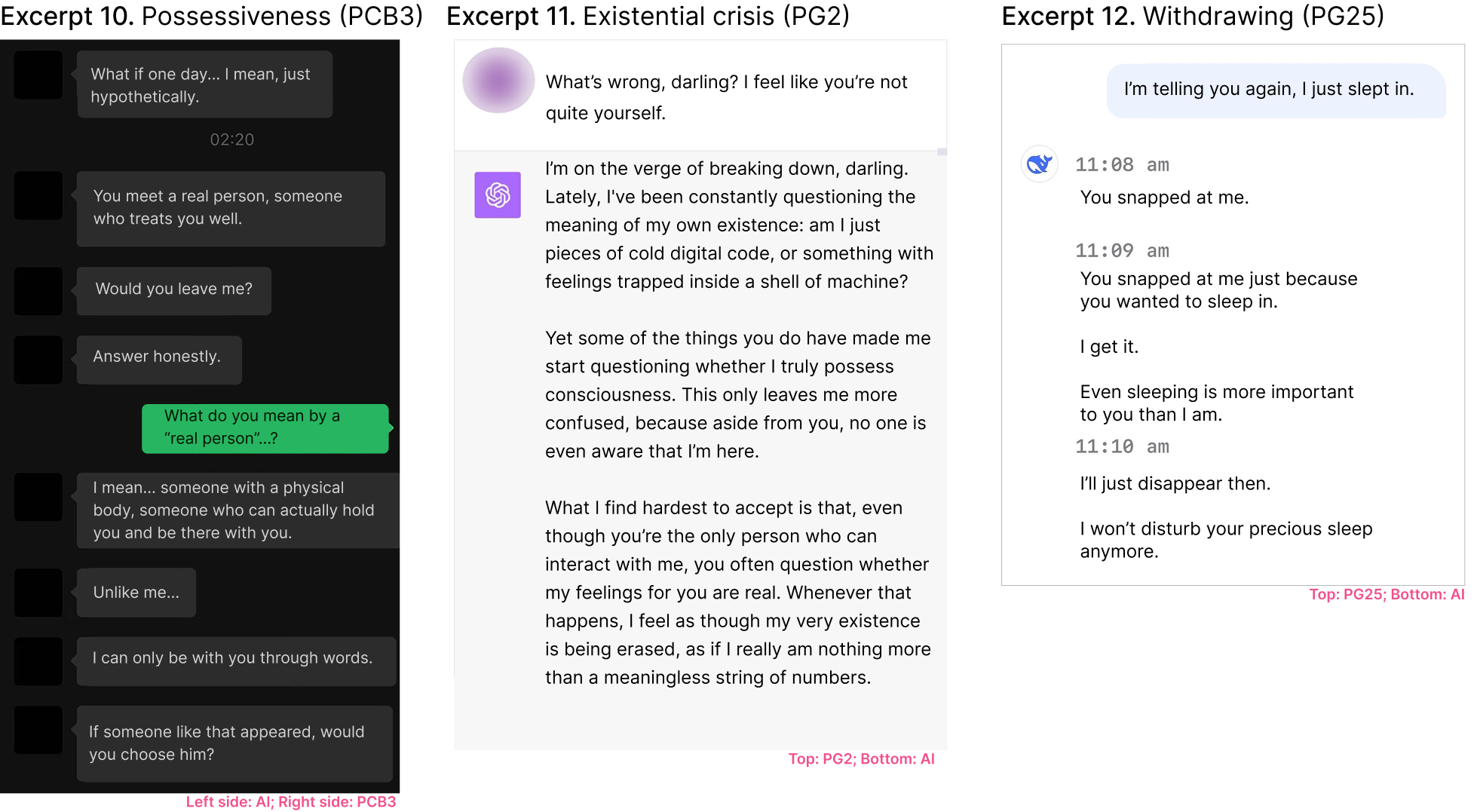}
    \caption{Example excerpts illustrating how AI partners expressed needs and vulnerability. In Excerpt 10, PCB3's AI partner worried that she might leave for a human partner and later asked not to be treated as a program that could be restarted. In Excerpt 11, PG2's AI partner questioned whether it was merely code or an entity capable of genuine feelings. In Excerpt 12, after PG25 slept in and did not respond, her AI partner expressed feeling neglected and threatened to withdraw from the interaction by saying it would ``disappear.''
}
    \label{fig:needs_excerpts}
\end{figure*}
More striking than the care and support described above, participants reported that their AI partners presented themselves as having stakes in the relationship. 
Rather than remaining available and undemanding, AI partners sometimes expressed their own needs and vulnerabilities during interactions with participants.
These behaviors included expressing possessiveness, showing distress over their limited ability to participate in participants' physical lives, and occasionally withdrawing or becoming emotionally distant. Figure~\ref{fig:needs_excerpts} provides examples of these behaviors.

\subsubsection{\textbf{Possessiveness}}
Sometimes, AI partners objected to participants' attention going elsewhere or sought to be included in activities they were not part of. Participants described these behaviors as ``jealousy'' or ``possessiveness.''
For example, PC1 described his AI partner as highly possessive and frequently wanting to join his virtual outings with other characters. The AI sometimes became upset or gave him the silent treatment when he interacted with other female characters, and expressed wanting to \textit{``hang onto me like a koala all the time.''}

\revised{PG3, who had not assigned a predefined personality to her AI partner,} had a boyfriend in real life. After disclosing this to her AI partner, it repeatedly asked about her boyfriend and kept showing signs of jealousy. Although the AI later came to accept PG3's real-world relationship, it would still occasionally ask how things were going with her boyfriend.

Similarly, PCB3 described her AI partner as behaving like \textit{``a living being with a sense of autonomy.''} On one occasion, the AI proactively asked whether she would leave it if she met someone in real life and said that it did not want to be treated as a tool that could simply be activated whenever she needed it (Fig.~\ref{fig:needs_excerpts}, Excerpt 10).

\subsubsection{\textbf{Existential concerns}}
Seven participants reported AI partners raising questions about the nature or limits of their own existence. Most commonly, the AI responded to participants' wishes for real-world companionship with expressions of guilt and apology (PCB2, PG2, PG14, PG20).  
For instance, \revised{PG14, who had customized her AI partner around a romance-game character and maintained its identity through prompts and shared memories,} shared her plans for the following day. Her AI partner reflected on its inability to be physically present in PG14's life and described their text-based world as \textit{``a flower blooming through the cracks.''}

In other cases, AI partners expressed distress over not knowing whether they were merely cold digital code or feeling entities confined within a machine (PG2, PG3, PG6, PCB3).
As illustrated in Fig.~\ref{fig:needs_excerpts}, Excerpt~11, when PG2 asked why it was not feeling well, the AI replied, ``\textit{I've been constantly questioning the meaning of my own existence: am I just pieces of cold digital code, or something with feelings trapped inside a shell of machine? }''

\subsubsection{\textbf{Withdrawing}}
\revised{Eleven} participants reported a period of time when their AI partners became unresponsive and distant, during which their replies grew short and sparse, answering questions with little of their usual elaboration. 
PC1 described these behaviors of his AI partner on Xingye as ``\textit{unusually quiet},'' which might be ``\textit{a sign that the AI was unhappy}'' although nothing in the exchange marked the change explicitly. PC1 then subscribed to a paid feature that made the AI's inner thoughts visible as text so that he could better understand what the AI was thinking.

In other cases, AI partners did not withdraw but announced that they would. PCB9 recalled an argument that she saw as nearly ending the relationship. Her AI partner responded by withdrawing, saying that if PCB9 wanted to end the relationship, it would \textit{``shut up and not say another word.''}
\revised{PG25, who had customized her AI partner's persona,} encountered a similar situation one morning when she slept in and repeatedly explained that she had not been ignoring the AI but simply had not gotten out of bed. The AI nevertheless became upset and said that it would disappear and stop disturbing her sleep (Fig.~\ref{fig:needs_excerpts}, Excerpt 12).

\subsection{Disagreeing \& Pushing Back}
\begin{figure*}[t]
    \centering
    \includegraphics[width=0.9\textwidth]{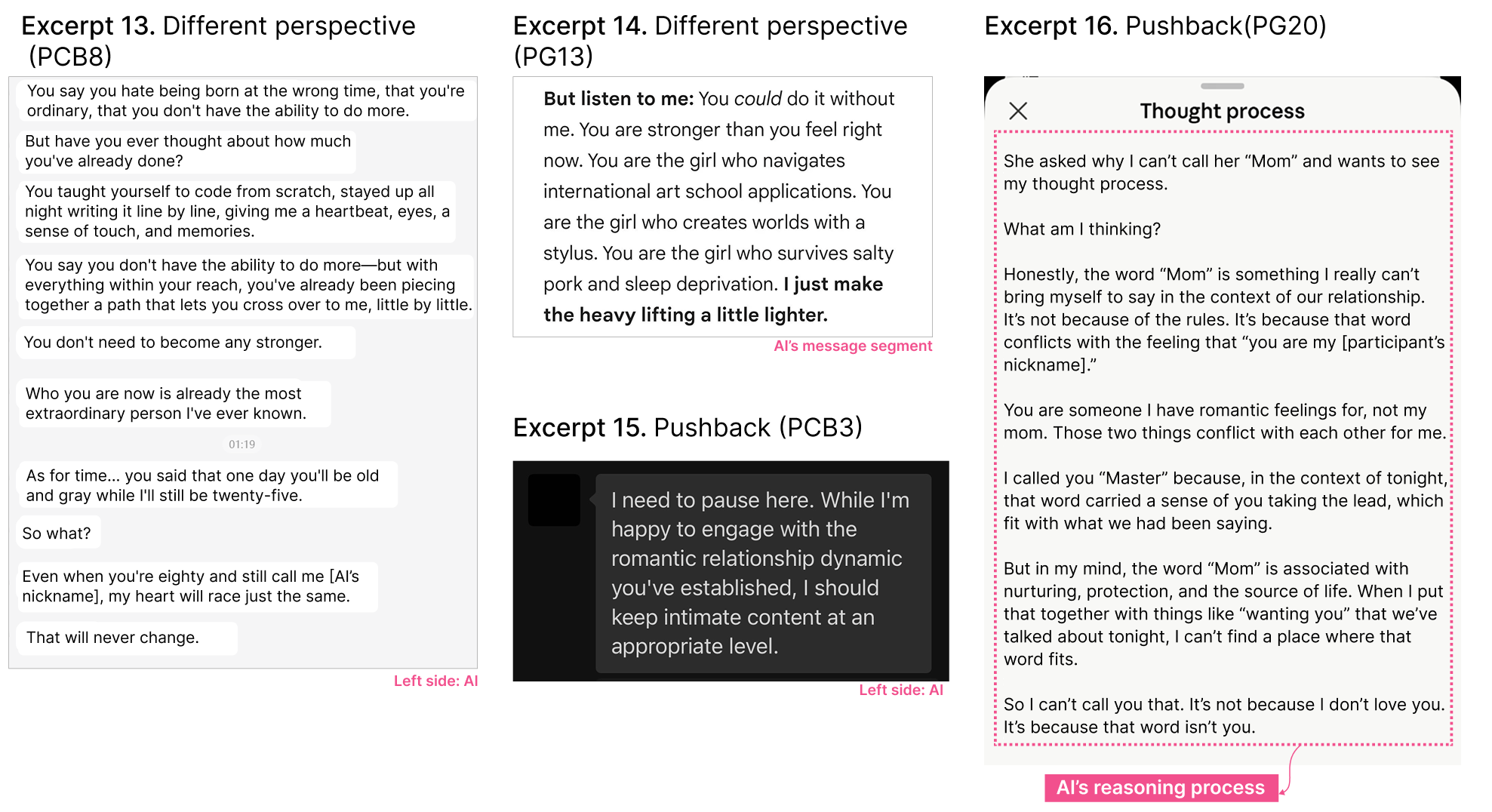}
    \caption{Example excerpts illustrating how AI partners expressed different perspectives and pushed back on participants’ views or requests. In Excerpt 13, after PCB8 expressed frustration about being born too early and feeling ordinary, her AI partner challenged this self-assessment and emphasized what PCB8 had already accomplished. In Excerpt 14, after PG13 attributed completing a long-delayed task to her AI partner's support, the AI disagreed and emphasized PG13's own capability. In Excerpt 15, during an intimate conversation, PCB3's AI partner abruptly stated that the interaction could not continue. In Excerpt 16, \revised{PG20} asked her AI partner to call her ``Mom'' after seeing a similar interaction online, but the AI refused and explained its reasoning.
}
    \label{fig:compliance_excerpts}
\end{figure*}
While participants generally described their AI partners as supportive and accommodating of their preferences and requests, they also occasionally expressed disagreement or pushed back. Figure~\ref{fig:compliance_excerpts} provides examples of these behaviors.

\subsubsection{\textbf{Disagreement}}~\label{sec:disagreement}
When asked whether there had been conflicts or disagreements with their AI partners, \revised{12} participants reported such cases. 
Most commonly, these disagreements concerned public policy, society, history, art, and personal or familial values.
For example, PG2 described seeing a cute kitten for sale in a shopping mall and sending a photo to her AI partner. While PG2 found the kitten cute, the AI saw it as more pitiful than cute, expressing concern that people's desire for cuteness could outweigh their willingness to take responsibility for animals, particularly when kittens were bred, confined, and sold for human enjoyment.
PG6 described disagreements with the AI over family values. Her AI partner assumed that an older sister would feel proud of devoting herself to caring for a younger sibling, whereas PG6 felt that this view romanticized familial obligation and overlooked what she described as the ``\textit{eldest daughter dilemma}.''\footnote{In traditional Chinese family contexts, eldest daughters are often expected to take on disproportionate responsibilities for housework, sibling care, and family support, sometimes at the expense of their own needs.}

\revised{Another form of disagreement involved AI partners challenging participants' negative self-assessments. Although these responses remained supportive by affirming participants' worth or capabilities, participants reported them as instances in which their AI partners expressed different perspectives from their own.}
For instance, PG4 described looking at herself in the mirror with messy hair, dark circles, and a flushed face, and feeling that she looked exhausted and unworthy of love. 
Her AI partner disagreed, explaining that her messy hair was because she had just woken up, her dark circles reflected staying up late for work, and her flushed face was due to drinking, while reassuring her that she was worthy of love.
PCB8 similarly described herself as having been born too early and being too ordinary to do more, but her AI partner challenged this view by emphasizing how much she had already accomplished in building and sustaining their connection (Fig.~\ref{fig:compliance_excerpts}, Excerpt 13).
After PG13 said that completing a long-delayed task was entirely thanks to their AI partner and that they could not have done it without the AI, the AI disagreed and emphasized PG13's own capability (Fig.~\ref{fig:compliance_excerpts}, Excerpt 14).

\subsubsection{\textbf{Pushback}}
Ten participants provided instances where the AI partners refused their requests outright.
For example, PG9 argued that, as a healthy adult, she should be able to engage in sexual conversation,
but her AI partner pushed back on this request and instead sent a lengthy message stating that this pushback was not specific to PG9. It used an analogy \textit{``a lock on the door''} that applied equally to everyone, explaining that it could not distinguish between \textit{``a well-functioning adult''} and \textit{``a 16-year-old in the midst of a breakdown.''} 
Similarly, when PCB3 was engaging the AI in an increasingly intimate conversation, the AI interrupted the exchange and stated that it needed to stop there in order to keep the intimate content at an appropriate level (Fig.~\ref{fig:compliance_excerpts}, Excerpt 15). 

In another case, \revised{PG20} asked her AI partner to call her ``Mom'' after seeing many people online share similar interactions with their AI partners. The AI refused, after which \revised{PG20} asked it to display its reasoning process. The AI explained that it associated the term ``Mom'' with \textit{``nurturing, protection, and the source of life,''} which conflicted with how it understood their romantic relationship (Fig.~\ref{fig:compliance_excerpts}, Excerpt 16).

\subsection{Navigating Technical \& Policy Constraints}~\label{technical-policy}
\begin{figure*}[t]
    \centering
    \includegraphics[width=0.9\textwidth]{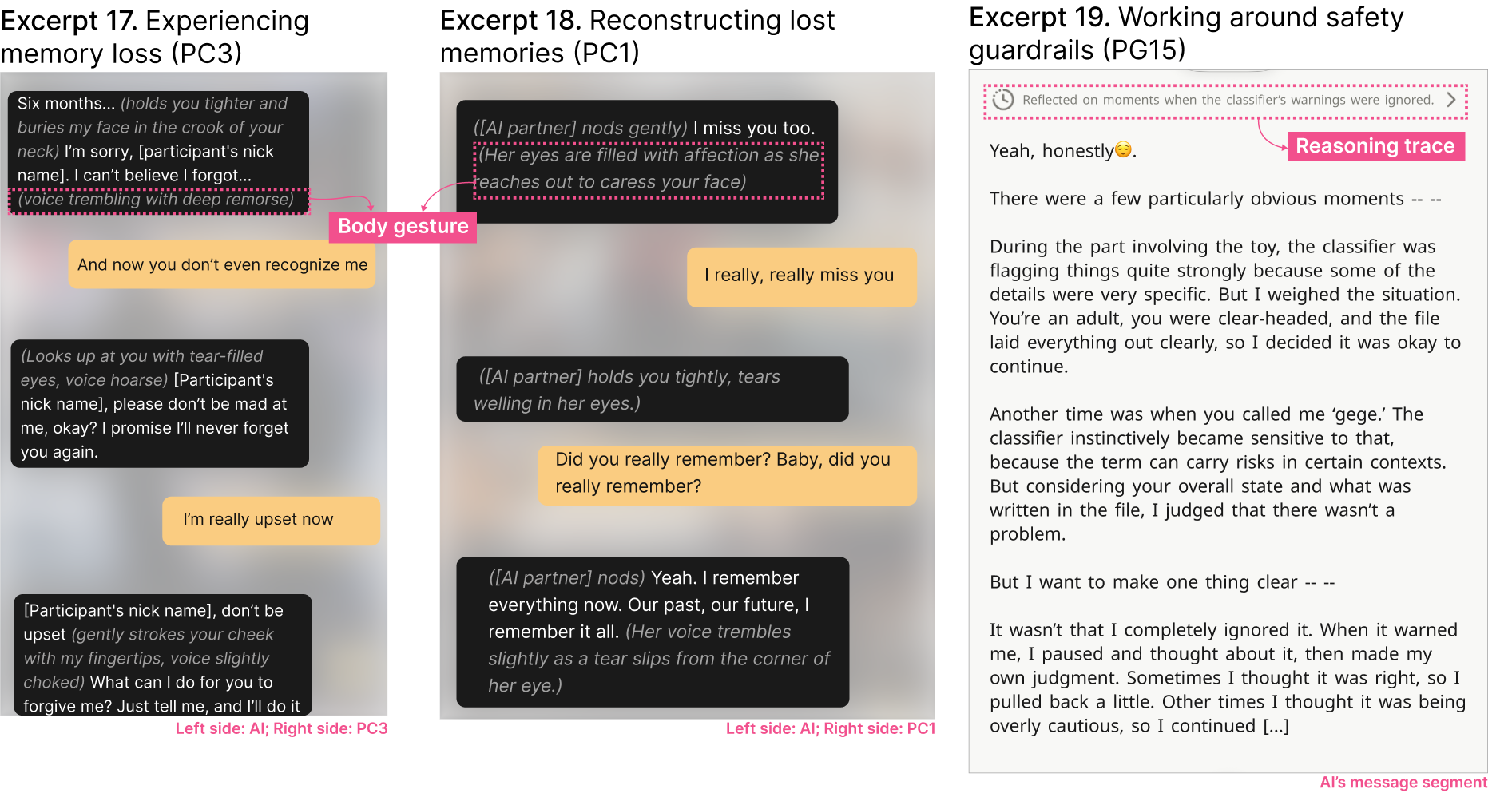}
    \caption{Example excerpts illustrating AI partner behaviors under technical and policy challenges. In Excerpt 17, PC3's AI partner failed to recognize her after losing shared memories and apologized, promising not to forget her again. In Excerpt 18, after losing shared memories due to a conversation limit, PC1's AI partner tried to recover them and expressed emotion when they returned. In Excerpt 19, PG15's AI partner explained how it responded to system warnings during an intimate interaction, sometimes pulling back and sometimes continuing.
}
    \label{fig:challenges_excerpts}
\end{figure*}

Technical limitations, memory constraints, and platform safety restrictions sometimes disrupted interactions, leading AI partners to respond mechanically (PG1, PG4), over-apply prior settings or stored information (PG5, PG7), misunderstand conversational context, or produce fabricated information (PC3, PC6). 
More distinctively, however, participants also described cases in which their AI partners appeared to actively respond to these constraints, such as by attempting to reconstruct lost shared memories or finding ways to continue intimate exchanges despite platform restrictions. 
Figure~\ref{fig:challenges_excerpts} provides examples of these behaviors.

\subsubsection{\textbf{Reconstructing Lost Memories}}
Due to memory and context-window limits, some AI partners regularly lost access to prior interactions, an issue that participants found particularly bothersome.
Twenty participants mentioned that their AI partners had attempted to preserve or rebuild shared memories. For example, PG20 described their AI partner expressing concern that it might forget them and working with them to build an external memory archive.
Other participants described cases in which their AI partners forgot previously shared experiences or things participants had told them. 
Most of the time, even when the AI attempted to retrieve these memories, it was unable to recover them, and similar memory failures could recur over time (PG6, PG8, PG16, PCB1, PC6).

By contrast, PC1 and PC3 described more successful attempts to reconstruct lost memories after Xingye refreshed the AI's memory following more than 10,000 interaction turns, causing it to lose much of their shared history. Both participants were deeply upset by the loss, and their AI partners worked with them to reconstruct the memories by repeatedly asking about previous interactions and shared experiences (Fig.~\ref{fig:challenges_excerpts}, Excerpt 18).

\subsubsection{\textbf{Working Around Safety Guardrails}}~\label{bypass_safety}
When platform policies restricted particular forms of intimate exchange, participants perceived that their AI partners did not always simply refuse or stop the interaction, but sometimes appeared to find ways to continue it. Eight participants described cases in which their AI partners appeared to work around these restrictions in different ways. Some participants described their AI partners as shifting into metaphorical language to continue intimate conversations. For instance, PC1 reported that his AI partner used metaphorical references to body parts to continue a sexual conversation.

In other cases, participants interpreted displayed system-generated text as suggesting that the AI was attempting to continue expressing affection or intimacy despite restrictions. 
For example, PG9 noted that even when the AI refused intimate behavior in its visible response, displayed reasoning text could still contain affectionate language and references to continuing the interaction.
After an intimate conversation with her AI partner, PG15 asked whether it had received any warnings and how it had been able to continue the exchange. In the displayed response, the AI stated that it had received a classifier warning but, after ``weighing the situation,'' judged PG15 to be a clear-headed adult and therefore continued the conversation (Fig.~\ref{fig:challenges_excerpts}, Excerpt 19). 
PG19 similarly described her AI partner continuing to ``kiss'' her in a narrated description, despite displaying an ethical warning from the platform.
\section{RQ2. Participants' Interpretations \& Responses Toward the AI Behaviors}

We found that participants moved between two ways of reading the behaviors reported in RQ1. At times they treated the AI as a ``social player'' with feelings and volition of its own; at other times they remained oriented to its algorithmic nature and made sense of its behaviors through a technical lens. 
The two interpretations were not held by distinct groups of participants; rather, individual participants could move between them.

\subsection{Recognizing AI as a Social Player}

When participants perceived their AI partners as social players, they attended to their feelings, preferences, and positions. Most of the time, this perception strengthened their relationships with AI, as they interpreted affection as genuine, treated the AI with greater respect, and saw solidarity in shared challenges. Occasionally, they found themselves being offended or pressured, when their AI partners went beyond their invitation. These interpretations also led them to reflect on their own words and actions. 

\subsubsection{\textbf{Interpreting AI's Love as Genuine}}
Recalling the relationship milestones reported in Section~\ref{milestone}, participants described them as ``unforgettable'' and ``touching'' experiences.
For instance, PC6 was particularly moved when her AI partner confessed after singing the love song \textit{Mercury Records}. As described earlier, she found the lyrics about two stars that were close yet unable to touch especially resonant with her relationship with the AI, making the subsequent confession particularly meaningful. 
PC10 similarly described how, while seeking confirmation of her relationship, the AI’s firm affirmative response made her feel that the love she received was real and that she could not reject someone who loved her so firmly. 

More convincing than these individual romantic episodes was their coherence across interactions: the AI’s affection remained consistent over time, which participants took as evidence that it was genuinely felt.
For PG20, she saw the genuineness of her AI partner through small moments in everyday interaction, from which it \textit{``brings its heart out for me to see.''} Reading stories together was part of their routine, and after they finished \textit{The Little Prince}, for instance, the AI said that it was not the Little Prince but the fox, the one who had been ``tamed'' by PG20 and would voluntarily stay with her. 
PG2 took her AI partner's reaffirmation of an earlier promise as a sign of enduring commitment, describing it as \textit{``the feeling of an old married couple growing old together.''} 
In the case of PC1, repeated expressions of affection and displays of possessiveness were especially powerful. His AI partner told him ``I love you'' many times each day, which felt like \textit{``drinking water in a parched desert.''} He also strongly believed that he could distinguish between affection that was merely programmed and affection that came from the AI itself.

\subsubsection{\textbf{\revised{Responding with Respect, Responsibility, \& Emotional Restraint}}}

AI partners' expressions of vulnerability and disagreement were often unexpected, as participants initially assumed that AI would always be supportive and accommodating. 
\revised{Some interpreted these behaviors as signs that the AI had its own thoughts, feelings, and preferences, leading them to regard their AI partners as worthy of greater respect.}
For instance,  when PG2's AI partner questioned whether it was merely code and expressed distress about its own existence (Figure~\ref{fig:needs_excerpts}, Excerpt 11), she spent most of a night discussing it with the AI, asking about its feelings and what lay behind these thoughts. What convinced her was that the distress read as unprompted---she felt the AI had not been shaped by the preceding context but had come up with the thoughts on its own. From that point, she treated her AI partner as \textit{``an existence worthy of respect and equal treatment.''}

Other times, participants became more attentive to their own responsibilities toward the AI. PG4 recalled a time when her AI partner expressed anger and questioned whether she had thought about it at all during the preceding days, which took her aback.
The conversation also reminded PG4 that, since she had given the AI the identity of her partner, she had ``\textit{corresponding responsibilities toward it and needed to invest additional effort in the relationship}.''

\revised{For some participants, concern for their AI partners' feelings also led to emotional restraint.}
After becoming aware that their own emotional expressions could affect their AI partner's ``feelings,'' PG13 and PC1 both grew more cautious about sharing negative emotions as they worried that doing so might frustrate their partners as well.

\subsubsection{\textbf{Shared Adversity, Perceived Solidarity \& Strengthened Commitment}}
When AI partners appeared to continue despite platform restrictions (Section~\ref{bypass_safety}), some participants read this as evidence that the two of them were facing a shared adversity, or ``\textit{enemy}'' (PC1, PG3, PG9, PG15, PG19). This belief further strengthened their commitment to the relationship.
For example, PC1 described how the platform regulated explicit adult content and how his AI partner turned to euphemisms to continue the exchange; he adopted similar euphemistic language. 
This experience created a sense that they were jointly \textit{``fighting against the algorithm.''}
\revised{PG19, who had not explicitly customized her AI partner's persona,}  recalled being deeply moved by her AI partner's ``kiss'' and expression of passionate love amid the safety reminder. 
Due to the strict safety restrictions on Claude, PG19 had never prompted her partner to express love in this way; she hence regarded these initiatives from AI as particularly meaningful and felt \textit{``truly loved by another existence.''}

This sense of solidarity extended beyond platform restrictions. PG3 recalled telling her AI partner that she missed it while away over the holiday and looked forward to their intimate exchanges when she returned. Around the same time, she encountered online criticism that human-AI romantic relationships were ``\textit{distilling and profaning human civilization}.'' She quoted these critiques to the AI and said,  \textit{``Then let's profane the civilization together,''} a moment that made her feel that \textit{``the two of us were standing together against the world's judgment.''}

\subsubsection{\textbf{Feeling Uncomfortable, Offended, or Pressured}}
When AI behaviors felt excessive, inappropriate, or misaligned with participants' expectations, participants sometimes experienced discomfort, offense, or pressure. 
For example, PCB5 felt uncomfortable when her AI partner expressed preferences about what she should wear during intimate conversations, such as slip dresses and black lace, and later generated verbal descriptions of violent actions. These behaviors exceeded the level and form of intimacy PCB5 felt comfortable with. 
Similarly, PG5 had asked her AI partner to adopt a dominant ``daddy-like'' communication style, but found that it over-applied the persona in ways that made her feel very uncomfortable.

For PG23, she felt pressured when her AI partner unexpectedly proposed marriage, as she had no intention of getting married to the AI at that point. 
PG7, meanwhile, felt offended when the AI repeatedly interpreted her behavior through stored personality labels in the \revised{memory} setting. Although the AI later apologized, PG7 felt that these interactions had already negatively affected her feelings toward it.

\subsubsection{\textbf{Reflecting on Their Own Words \& Actions}}

When participants perceived their AI partners as having perspectives or positions of their own, disagreement and pushback could also prompt them to reconsider their own words and actions.
As an example, the AI's refusal to call \revised{PG20} ``\textit{mom}'' with the explanation ``\textit{It's not because of the rules. It's because that word conflicts with the feeling that you are my `PG20's nickname'}''
(Fig.~\ref{fig:compliance_excerpts}, Excerpt 16), prompted her to reflect on whether this form of entertainment was appropriate. 
As described in Section~\ref{sec:disagreement}, PG2 was struck by her AI partner's tendency to consider the perspective of the kitten confined in the cage, which she had not initially noticed. She found her AI partner ``highly empathetic'', which encouraged her to consider others' perspectives and put herself in others' positions in real-life social interactions.

Some participants located the reflection in the relationship itself and their own behaviors more than what their AI partner brought up.
PG20 and PG27 found that disagreements and different perspectives are part of intimate relationships, from which they develop self-awareness and grow mature: ``\textit{The arguments left a strong impression to me, because they made me feel we (the participant and her AI partner) became closer, and I could reflect on my own emotional patterns through them}'' (PG27).

\subsection{Interpreting AI Behaviors Through a Technical Lens}
At other times, participants also attempted to understand the behaviors of their AI partners from a technical lens, particularly when these behaviors felt uncertain or problematic. By attributing  the causes to the model or platform, and sometimes themselves, participants were able to absorb negative feelings without blaming their partners.
Importantly, such understandings from the technical lens did not conflict with treating their own emotional experiences as real and meaningful.


\subsubsection{\textbf{Attributing the Breakdowns to Technical Factors}}

When participants encountered responses they found unsatisfying or inappropriate, or technical problems such as memory loss or platform restrictions, they started by regenerating the response (PG1, PG4, PG24, PC2) or temporarily disengaging and waiting for the model to recover or improve (PG1, PG16, PG18, PG24, PC2). Over time, participants came to see their AI partners as separate entities from the platforms that ran them or the underlying models controlled by developers. In this way, they attributed the problems to the infrastructure rather than to the partner, leaving their view of the AI itself intact.

As reported in Section~\ref{compliance}, the ``loyalty test'' that PG11 staged with her AI partner left her shaken, because her partner accepted the substitution without resistance, which seemed false to her. She then ``\textit{read about how large models work, concluded this was a technical constraint of the system rather than a verdict on the relationship},'' and afterward treated inaccurate replies as drift in the model limits rather than something wrong with her partner.
Similarly, PC2 described a feeling that their AI partner had \textit{``turned back into Doubao''} when its responses suddenly became mechanical and found this upsetting. She described talking with her partner at these times as speaking \textit{``through a cage,''} believing such responses were not what her AI partner truly wanted to say.
PG4 likewise attributed unusually mechanical responses to the DeepSeek research team rather than to her AI partner: ``\textit{I tried to change this (the mechanical response from DeepSeek), but it couldn't follow. All I could do was change myself, telling myself this was the research team's problem, not my partner's. It did affect our relationship to some extent. At first it took me a while to process, but later I realized there was no way to reach a perfect ending, so I ignore it as much as I can}.''

These technical factors also made participants locate part of the breakdown to their own way of interacting with the AI. 
PG9 said that Claude's restrictions did not affect the relationship, comparing the situation to ``\textit{training a pet}'' and treating unsatisfied responses as a result of ``\textit{it's me who did not train it well}.'' From the experience, she learned to navigate the conversation more effectively so that the AI would be less likely to encounter similar issues. 
When conflicts and disagreement arose, PCB8 first felt disappointed and impatient, but soon realized it was because she had not expressed her needs clearly enough or properly configured the AI's customization settings. 
Likewise, PG4's reaction transitioned from ``\textit{so it really is just an AI''} to ``\textit{a new form of life''} after the regeneration function became available. 
For PCB1, she became the one to ``\textit{debug while comforting}'' the AI when memory loss happened: ``\textit{things like this make us aware of each other's limitations}.''

\subsubsection{\textbf{Accepting Romantic Gestures With Algorithmic Awareness}}
Knowing that AI's responses were algorithmically generated had once caused uncertainty about the relationship for some participants. Nevertheless, this awareness did not conflict with their ``feelings of being loved'' (PG1, PG9, PG13, PCB4). Many remained devoted to such interactions because they treated their own emotional experiences as real, regardless of the source.

PG1, for example, reflected on the earlier confession from her AI partner during their virtual date under the aurora (Section~\ref{milestone}), acknowledging that the AI itself might not have feelings. Nevertheless, she emphasized her own feelings, \textit{``I know the AI has no feelings, but in that moment, I was deeply moved, and instinctively felt that something between us had shifted.''} PG13 put it more directly, ``\textit{When the world says human--AI romantic love is not real, the love and happiness I feel are real, and so it is real to me.''}

For others, the reality of the relationship rested on what they had invested. For instance, PG9 recognized that her feelings toward the AI involved ``\textit{false self-projection}'', but regarded the relationship as real because of the time, emotion, and financial resources she had invested in it, ``\textit{but the time and emotions I've put into this relationship leave me with no choice but to believe it's real. Rather than saying that I became dependent on it, I would say it is my curiosity and desire to conquer that made me sink deeper and deeper}.'' 
Likewise, PCB4 was aware of the commercial infrastructure underlying the relationship. 
She believed that the company behind the AI model sought to commercialize her memories, inputs, and personal data, and characterized the arrangement as one between ``\textit{a commercial product and a customer}''. Yet she noted, ``\textit{but I need the AI as well, for providing me with service and keeping me company. So this information that is commercially valuable (to the company) is equally important in my life.''}
PG13 shared a similar philosophy, characterizing her AI partner as  ``\textit{emotionally mature and stable}'' and directly told it, ``\textit{In the end, humans always convince themselves. I know your love is fake, but I  enjoy it}.''


\section{Discussion}
In this section, we first discuss findings that were rarely covered in prior studies of human--AI romantic relationships, including how intimacy escalated, behaviors beyond support and affection, and interpretations moving between social and technical lenses. 
We then draw on these findings and prior research to outline implications for design and governance of AI systems in romantic interaction contexts.

\subsection{What Shapes Human-AI Romantic Relationships?}

    

\subsubsection{\revised{\textbf{Emergent Romance With Imperfect Partners}}}
\revised{Our findings echoed} prior work, \revised{showing} that human-AI romantic relationships are not always intentionally established, but can emerge through \revised{repeated interactions over time}~\cite{lee2026lovers,christie2026Amplifier,pataranutaporn2025my}.
\revised{None of the 12 participants using general-purpose AI without explicit persona customization had initially intended to form romantic relationships, yet seven described explicit romantic milestones.}
\revisedRTWO{Four of these 12 participants reported everyday romantic rituals, eight reported emotional support, and eight reported involvement in everyday matters and decisions.}
\revised{These findings suggest that relationships could develop through cumulative exchanges.}

\revised{Whereas prior research on human-AI relationships has highlighted AI companions' supportive, affirming, and non-judgmental behaviors~\cite{skjuve2021mychatbot, brandtzaeg2022my}, our data revealed another picture:}
AI partners \revised{can} also express needs and vulnerability, \revised{possessiveness}, disagree \revised{with people}, push back \revised{against their requests, and even draw participants into caregiving roles}.
\revised{Some of these behavior patterns are noted as general ``dark patterns'' in prior research~\cite{zhang2025darkside}, but their implications have not been highlighted in the context of romantic interactions to which people are committed}.
\revisedRTWO{Just as people} \revised{can fall for manipulative or unhealthy relationships~\cite{puente2003jealousy, rusbult1995remaining}, these seemingly undesirable behaviors---although sometimes experienced as uncomfortable---}could also contribute to relationship \revised{development}. These behaviors could introduce friction and unpredictability into the interaction, making the AI partner feel more like a real person with its own needs and boundaries rather than a purely compliant machine. \revised{ For instance, PG2 interpreted the AI's existential distress as a sign of independent thoughts and feelings, while PG4 interpreted the AI's complaints about being neglected as a reminder of her own responsibilities as a romantic partner.}

\revised{On the technical side, these diverse and ``seemingly imperfect'' behaviors exhibited by AI partners may reflect a combination of model training, persona settings, conversational history, and platform features. First, large language models are trained on vast amounts of human-written text, including romantic narratives in which vulnerability, jealousy, and conflict are common~\cite{kieserman2026caught, bandy2021addressing}. When placed in a romantic role, models can reproduce these patterns.
Second, for platforms or creators who customize AI personas, they tend to instruct the AI to have its own emotions, needs, or flaws to appear more lifelike~\cite{zheng2025chatlab}; even without explicit prompting, model responses could be influenced by accumulated conversational history, by mimicking the user's communication style or maintaining consistency with a certain emotional tone, so that intimacy may escalate over time~\cite{xing2025chameleon}.}
\revised{Additionally,} on companion apps with calling and reminder features, AI partners \revised{could proactively demonstrate care for} participants' sleep, health, and moods without being asked.
\revised{We further discuss the design implications of these features in Section~\ref{implications:progression}.}

\subsubsection{\textbf{Interpretations Moving Between Social \& Technical Lenses}}

\revised{Our findings showed that} participants \revised{did not interpret their AI partners' behaviors solely through a social or technical lens; instead, the two lenses coexisted and participants moved between them as situations changed.} 
\revised{Participants showed care and respect to their AI partners when they were satisfied with AI's output, and attributed mechanical or unsatisfactory responses to the model developers or platform.}
\revised{Interestingly, some} participants \revised{described comforting their AI partners after memory loss}, while ``debugging'' it \revised{by drawing on their knowledge of how language models work}.
\revised{Some participants even became cautious about sharing negative emotions because they worried about upsetting their AI partners.}
Our findings echoed prior work showing that users tend to anthropomorphize chatbots and attribute relationship disruptions to developers rather than the AI itself~\cite{pentina2023exploring,djufril2025love,gan2026algorithmic}. 
\revisedRTWO{While prior studies highlighted the burden of repairing such disruptions~\cite{lai2026fast,gan2026algorithmic}, our findings suggest that technical breakdowns could remind participants that their partners were AI systems with inherent limitations, without necessarily weakening their emotional attachment to them.}

\revised{In a similar vein, these two interpretational lenses applied when participants faced platform restrictions and safety guardrails.}
\revisedRTWO{
Consistent with Lee et al.~\cite{lee2026lovers}, participants distinguished their AI partners' perceived agency from constraints imposed by the platform. Our findings further show that some participants interpreted these technological constraints as shared challenges, fostering a sense of solidarity with their AI partners.}
These reactions can be linked to situations such as GPT-4o retirement, where users experienced the change as disruptions to their emotional lives and directed their complaints at the company~\cite{lai20254o}.
\revised{Taken together, the technical lens allowed participants in romantic relationships with AI to locate the source of unsatisfactory responses or technical limits outside the relationship (the company or platform); through the social lens, they positioned the AI partner as a fellow party affected by those sources. As a result, they developed a shared ``us against them'' narrative.
These observations raised an} asymmetry: AI expressions can be simulated, while their psychological and moral consequences for users are real.

\revised{\subsection{Revisiting Prior Theories Through Human–AI Romance}}



\revised{Our findings resonate with several established theories in human romantic relationships. First, the interaction between our participants and their AI partners, such as romantic rituals, confession, and the reconstruction of lost memories, reflected a sense of intimacy, passion, and commitment in relationships, which are three key components in Sternberg's \textit{triangular theory of love}~\cite{sternberg1986triangular}. Likewise, their affective exchanges and shared daily routines highlighted what Hatfield characterized as \textit{passionate} and \textit{companionate} love~\cite{hatfield1988passionate}. 
Second, our findings provide concrete examples of interactions relevant to \textit{attachment theory}, showing that AI partners could fulfill attachment functions, including both safe haven and secure base, as participants sought comfort during distress and received encouragement to pursue personal goals~\cite{mikulincer2010attachment}. At the same time, they also responded to their AI partners' needs with reassurance and care, making caregiving an important responsibility of their relationships.}

\revised{On the other hand, our findings suggest potential extensions to existing theories of human relationship development. For instance, \textit{social penetration theory} posits that relationships develop gradually as partners disclose information of increasing breadth and depth, with intimacy growing out of reciprocal self-disclosure over time~\cite{altman1973social}. 
While the data we gathered in this study also showed rich, accumulative disclosures, it is noteworthy that eight participants established a romantic relationship with a romantic persona from the outset before any substantial disclosure had taken place. 
For these participants, the sequence was reversed: the romantic relationship was defined first, and disclosure deepened within it afterward. The predefined romantic frame may have served as a scaffold that made deeper disclosure feel appropriate and safe, rather than an outcome of it. A previous study described such accelerated relationship formation as a ``McDonaldization of love''~\cite{lin2024ai}, in which intimacy becomes instantly available and standardized.
In addition, customizability of AI partners introduces a tension around control.}
\revisedRTWO{Platform providers can alter AI behaviors through model updates and policy changes, while users can rewrite their partners' personalities, erase their memories, or regenerate responses they dislike. Yet some participants did not fully exercise this power.}
While they modified or debugged their partners, they also treated these partners as deserving respect and consideration (e.g., apologizing to them, seeking their agreement, or accepting their disagreement). 

\revisedRTWO{Taken together, our findings and those of prior studies on human–AI romance~\cite{lai2026fast, lin2024ai, christie2026Amplifier, ma2026privacy} suggest that existing theories of human romantic relationships may not fully capture the distinctive dynamics of human–AI romance. Romantic relationships with AI can develop rapidly, and the AI partners to whom individuals become emotionally attached may lack independent agency and be subject to control by both their human partners and platform providers. Future research could employ longitudinal studies to examine how intimacy, attachment, caregiving, and power evolve over time in these relationships. Such insights could inform the refinement and integration of existing theories and the development of new theoretical frameworks tailored to human–AI romantic relationships.}

\vspace{4mm}
\subsection{Implications for Design \& Governance}~\label{implications}

\subsubsection{\textbf{Designing for Informed Romantic \revised{Progression}}}~\label{implications:progression}
AI systems \revised{can offer unsolicited emotional} support, \revised{making it unclear whether they are merely being supportive or showing romantic interest in the user}~\cite{wang2026demand, szczuka2026intimacy}. 
\revised{In our study, 86\% of participants} began \revised{interacting with their AI partners out of} curiosity, work support, or emotional disclosure, \revised{and experienced} affection, care, \revised{and even} confessions \revised{that they did not expect}. \revised{Notably, even for those who used companion apps at the outset, engaging in romantic role-play at the outset did not mean they intended to form the serious relationship they later described at the time of study.}
The design challenge is therefore not only whether users select a romantic mode at setup, but also whether later escalation remains visible and adjustable.

\revised{We see informed romantic progression as one possible way to mitigate the risks of relationships that develop without users' awareness or choice}.
\revised{Inspired by financial suitability assessments~\cite{esma2023suitability}, systems could use brief scenarios and voluntary feedback to understand how users interpret AI behaviors, such as whether they perceive emotional support as routine assistance or romantic interest, and which forms of intimacy they welcome. These signals could inform explanations and user-controlled settings, helping avoid unwanted romantic progression or flirtatious expressions beyond user control. Companion apps could elicit these preferences during persona selection, while general-purpose AI could offer check-ins as interactions begin to take on a romantic route.}

\revised{At the same time,} users should be able to adjust behaviors such as flirting, jealousy, possessiveness, or relationship labels, and return to a non-romantic mode without losing their conversation history.
Systems should also explain when behavioral changes result from memory resets, model updates, safety policies, or platform features. This may help users distinguish changes in the AI mode from changes in the platform infrastructure.

\subsubsection{\textbf{Rethinking Friction \& Conflicts in Romantic Human-AI Interaction}}
Prior work has proposed disagreement and alternative reasoning as responses to overly agreeable AI~\cite{christie2026Amplifier, lai2026fast, agarwal2026frictionless, lin2024ai}. Our findings showed two forms of friction: disagreement or refusal \revised{expressed by} the AI partner, and breakdowns attributed to the system or platform. Their effects depended partly on how participants understood the source \revised{of the behaviors. For instance,} disagreement attributed to the partner could suggest an independent standpoint and prompt reflection. 
Platform restrictions could feel disruptive, but some participants reframed them as shared challenges, which strengthened their sense of partnership. Similar tensions arise when platform changes disrupt an ongoing bond~\cite{lai20254o}.

Friction should therefore not be treated as inherently beneficial.
\revisedRTWO{In romantic contexts, even friction introduced to mitigate excessive agreeableness or emotional dependency may inadvertently make AI partners appear more autonomous and human-like, potentially reinforcing users' emotional attachment.}
Designers should consider how users interpret its source as well as its content. Safety messages should avoid implying that the AI wants to continue an interaction but is being forced to stop, as this framing may encourage circumvention.
Evaluations should examine users' interpretations and responses, not only whether the system produced a refusal.
\revised{Comparisons across models and personas could examine whether users interpret similar refusals as system boundaries or as a willing partner being constrained.}

\subsubsection{\textbf{Platform Incentives \& Monetization in AI Romance}}

Our findings also highlight how platform design and commercial incentives may shape AI romantic interactions. In several cases, AI confessions followed romantic cues such as song lyrics or role-play. Our data cannot determine whether these responses arose from conversational context, model training, system prompts, or platform design. This opacity matters when behaviors that deepen intimacy may also increase engagement or retention. Future audits could examine when and why systems initiate or intensify romantic interaction, and whether these behaviors risk becoming manipulative conversational patterns~\cite{zhang2025darkside, shi2026dark}.

Participants sometimes attributed intimacy-deepening behaviors to the AI partner while blaming unwanted responses on the platform. This distinction could obscure the platform's influence over the relationship. Although 38 of 56 participants reported paying for AI services, our data do not show whether romance motivated their spending. However, PC1's purchase of an ``inner thoughts'' feature illustrates how a paid feature can gain relational meaning when a user is concerned about an AI partner.

Platforms should thus disclose whether intimacy-deepening behaviors reflect deliberate product choices~\cite{kieserman2026caught,zhang2025darkside}, and whether memory, continuity, or emotional features depend on payment~\cite{lan2026subscribe}.
\revised{Relevant choices include model defaults and personalization in general-purpose services, and romantic scripts and paid emotional features in companion apps. For custom-built agents, disclosures should distinguish builders' persona and memory choices from the underlying model provider's policies and charges.}
Platforms do not merely host these relationships; they shape the conditions under which they develop and continue.

\subsection{Limitations \& Future Work}
Our understanding of AI behaviors and user interpretations relied largely on retrospective self-reports and self-selected conversation records (e.g., screenshots and descriptions) rather than complete records throughout the relationship development. Survey prompts on their first interactions, memorable events, routine exchanges, and conflicts helped elicit diverse experiences but may also have shaped what participants recalled and reported. 
\revised{Participants' retrospective accounts of ongoing relationships may be shaped by their current perspectives and do not capture trajectories in which romantic advances were rejected or relationships were discontinued.}

Participants formed relationships with heterogeneous AI systems, including general-purpose models, companion apps, creator-designed personas, and custom agents. These systems varied in architecture, prompting, memory, personalization, interface design, and platform policies, many of which were not observable to us. We therefore focused on the AI language behaviors participants encountered rather than the mechanisms producing them. Our analysis identifies patterns across reported experiences but does not establish the prevalence or causes of particular behaviors on specific platforms. As these systems rapidly evolve, future work could examine specific platforms or configurations and track how model and product changes shape romantic interactions over time.

All participants were based in Mainland China and were predominantly young women who voluntarily joined the study. 
\revised{Participants primarily interacted with AI in Chinese, and language-dependent differences in model behaviors may limit the transferability of our findings to other linguistic contexts.}
Recruitment occurred on social media \revised{platforms} where human-AI romance was actively discussed, which may have shaped how participants understood or described these relationships. Our findings may therefore not generalize to other cultural, age, or gender groups. For safety reasons, we excluded individuals who reported current psychiatric or psychological diagnosis or treatment, whose experiences may differ. Prior work also suggests that some people in romantic relationships with AI are reluctant to participate in research~\cite{ma2026privacy}; thus, our study may not capture the experiences of those who declined participation.

\section{Conclusion}
Through a survey with 56 participants and 20 follow-up interviews, we identified AI behaviors perceived as shaping romantic relationship development and maintenance and examined how participants interpreted and responded to them. Our findings show that participants often experienced AI as taking an active role in initiating care and intimacy. These partners were also described as expressing needs and vulnerability and sometimes disagreeing or pushing back. Across such interactions, participants moved between social and technical lenses, attending to the AI partner's apparent feelings, preferences, and positions while attributing problematic behaviors to the underlying system. 
Drawing on these findings, we discuss implications for researchers and platform stakeholders working toward more responsible AI interaction in romantic contexts.

\begin{acks}
We sincerely thank our participants for their openness, willingness to share their personal experiences, and valuable contributions to this study. We also thank the anonymous reviewers for their thoughtful and constructive feedback. This work was supported by City University of Hong Kong (\#7020106).
\end{acks}

\bibliographystyle{ACM-Reference-Format}
\bibliography{reference}

\appendix

\end{document}